\documentclass[11pt]{article}
\usepackage{authblk}
\usepackage[utf8]{inputenc}
\usepackage[T1]{fontenc}
\usepackage{amsmath,amssymb,amsthm,mathtools}
\usepackage{enumitem}
\usepackage[margin=2.7cm]{geometry}
\usepackage[colorlinks=true,linkcolor=blue,citecolor=blue,urlcolor=blue]{hyperref}

\usepackage{todonotes}
\usepackage{authblk}

\newtheorem{theorem}{Theorem}[section]
\newtheorem{lemma}[theorem]{Lemma}
\newtheorem{proposition}[theorem]{Proposition}
\newtheorem{corollary}[theorem]{Corollary}
\newtheorem{conjecture}[theorem]{Conjecture}
\newtheorem*{theoremA}{Theorem A}
\newtheorem*{theoremB}{Theorem B}
\newtheorem*{theoremC}{Theorem C}
\newtheorem*{theoremD}{Theorem D}
\theoremstyle{definition}
\newtheorem{definition}[theorem]{Definition}
\newtheorem{convention}[theorem]{Convention}
\newtheorem{example}[theorem]{Example}
\newtheorem{problem}[theorem]{Problem}
\theoremstyle{remark}
\newtheorem{remark}[theorem]{Remark}

\newcommand{\N}{\mathbb{N}}
\newcommand{\Z}{\mathbb{Z}}
\newcommand{\Q}{\mathbb{Q}}
\newcommand{\R}{\mathbb{R}}
\newcommand{\F}{\mathbb{F}}
\newcommand{\Qbar}{\overline{\mathbb{Q}}}
\newcommand{\RT}{\mathrm{RT}}
\newcommand{\LT}{\mathrm{LT}}
\newcommand{\HS}{\mathrm{HS}}
\newcommand{\Fb}{\overline{F}}
\newcommand{\Ft}{\widetilde{F}}
\newcommand{\Nb}{\mathcal{N}}
\newcommand{\cP}{\mathcal{P}}
\newcommand{\GCA}{\mathrm{GCA}}
\newcommand{\Spm}{\Sigma_b^{\pm}}
\renewcommand{\Im}{\operatorname{Im}}
\DeclareMathOperator{\End}{End}
\DeclareMathOperator{\ord}{ord}

\title{Real Numbers Generated by Cellular Automata}
\author[1]{Niccol\`o Castronuovo\thanks{Corresponding author. Email: \texttt{niccolo.castronuovo2@unibo.it}}}
\author[2]{Alberto Dennunzio\thanks{\texttt{alberto.dennunzio@unimib.it}}}
\author[1]{Luciano Margara\thanks{\texttt{luciano.margara@unibo.it}}}
\affil[1]{Department of Computer Science and Engineering, University of Bologna, Campus of Cesena, Italy}
\affil[2]{Department of Informatics, Systems and Communication, University of Milano-Bicocca, Italy}
\date{}

\begin{document}

\maketitle

\begin{abstract}
We study real numbers whose base-$b$ digits are produced by a cellular automaton (CA) started from a finite configuration and read at a fixed cell, by analogy with automatic real numbers, whose digits are produced by finite automata. We prove two main results. First, for every finite group $G$, every group cellular automaton (GCA) on $G$ and every finite initial configuration, the elementwise $\ell$-part of the space-time diagram is a two-dimensional $\ell$-automatic array for every prime $\ell$; hence every column is a finite coding of a tuple of $\ell$-automatic sequences, one for each prime $\ell$ dividing $|G|$.
Second, every real algebraic number is generated in real time by a CA, in every base; hence the natural CA analogue of the Hartmanis--Stearns conjecture is false. For $\sqrt2$ we give a small explicit automaton of radius~$2$;
The same method shows that $e$, the Champernowne and Copeland--Erd\H{o}s numbers and all numbers with morphic digit sequences are generated in real time; in particular every morphic sequence is a column of a CA. From the first result and the work of Adamczewski--Bugeaud and Adamczewski--Faverjon we derive transcendence results for numbers generated by GCAs, including an explicit new transcendental number built from trinomial coefficients modulo~$6$. We also show that GCA numbers have polynomial factor complexity, and we discuss which real numbers can and cannot be generated by GCAs and by general CAs.
\end{abstract}

\noindent\textbf{Keywords:} cellular automata; group cellular automata; automatic sequences; real-time computation; transcendence; Hartmanis--Stearns conjecture; algebraic numbers.

\noindent\textbf{2020 MSC:} Primary 68Q80; Secondary 37B15, 11B85, 11J81, 11K16.

\section{Introduction}

A real number is \emph{automatic} if its base-$b$ digits form an automatic sequence, i.e.\ they are produced by a finite automaton reading the base-$k$ representation of the index. 
Automatic numbers sit at the bottom of the hierarchy of computable numbers, and their arithmetic nature is well understood: an automatic real number is either rational or transcendental~\cite{AB07}, and if $\xi_1,\dots,\xi_r$ are irrational automatic numbers in the same base, $\xi_i$ being generated by a $k_i$-automatic sequence, with $k_1,\dots,k_r$ pairwise multiplicatively independent (i.e.\ $\log k_i/\log k_j\notin\Q$ for $i\ne j$), then $\xi_1,\dots,\xi_r$ are algebraically independent~\cite{AF26}.
At the other end, Hartmanis and Stearns~\cite{HS65} asked whether an irrational algebraic number can be computed in real time by a multitape Turing machine, i.e.\ with its $n$-th digit printed after $O(n)$ steps, and conjectured that it cannot. The question is open; even the transcendence of very simple real-time computable numbers is unknown~\cite{ACL20}.

Cellular automata provide a natural intermediate model. A CA started from a finite configuration, read at a fixed cell, produces a sequence of symbols in real time. Fischer~\cite{Fis65} showed that such a device can mark exactly the prime times, a sequence that is not automatic in any base. We therefore define the classes $\RT_b$ and $\LT_b$ of real numbers whose base-$b$ digits are produced by a CA in real time and in linear time (Definition~\ref{def:RT}), and ask two questions:
\begin{enumerate}
\item Which CA-generated numbers can be proved rational or transcendental, as for automatic numbers?
\item Does the CA analogue of the Hartmanis--Stearns conjecture hold?
\end{enumerate}
We answer the second question negatively in the strongest possible way, since every real algebraic number is generated in real time, and we give a substantial positive answer to the first for the algebraically defined class of group cellular automata.

\subsection*{Contributions}

\begin{theoremA}[Theorem~\ref{thm:A}]
For every GCA over a finite group and every finite initial configuration, the elementwise $\ell$-parts of the space-time diagram are two-dimensional $\ell$-automatic arrays.
\end{theoremA}
This extends the classical fact that linear CA over $\Z/p\Z$ have $p$-automatic space-time diagrams~\cite{AvHPS96} to arbitrary finite groups, including non-abelian and non-nilpotent ones, where different primes interact.

The notions used in Theorem~B (separable output maps, the tameness hypothesis and the primes involved) are defined in Section~\ref{sec:transcendence}.

\begin{theoremB}[Theorems~\ref{thm:separable} and~\ref{thm:B}]
Real numbers generated by GCAs are rational or transcendental for every separable output map (any number of primes), and for every output map under an explicit tameness hypothesis when at most three primes are involved.
\end{theoremB}
For radius-$1$ linear CA over $\Z/6\Z$ this covers all $216$ rules except $4$ (Corollary~\ref{cor:Z6}). As an explicit instance, the base-$6$ number whose digits are the trinomial coefficients $[x^{t+1}](1+x+x^2)^t$ reduced modulo $6$ is transcendental (Theorem~\ref{thm:trinomial}).

\begin{theoremC}[Theorem~\ref{thm:C}]
$\sqrt2-1\in\RT_2$.
\end{theoremC}
The construction is explicit, and an implementation has been checked on the first $5000$ digits.

\begin{theoremD}[Corollary~\ref{cor:RTLT} and Theorem~\ref{thm:algebraic}]
$\RT_b=\LT_b$, and every real algebraic number belongs to $\RT_b$, for every $b\ge2$.
\end{theoremD}
The first statement is immediate: if $F$ produces the $n$-th digit at time $\lambda n$, then $F^\lambda$ produces it at time $n$. The substantial step behind the second statement is a regularization theorem (Theorem~\ref{thm:regularization}): a CA that emits the digits in order, at irregular times, the $n$-th one by time $\lambda n+C$, can be turned into a real-time generator, also when it emits signed digits that must be converted with a lookahead. The generator for algebraic numbers uses a generator that keeps, as registers, all the Taylor coefficients of the minimal polynomial at the current approximation; this makes every update local.

The same regularization gives further members of $\RT_b$: the number $e$ (Theorem~\ref{thm:e}), through an infinite, pipelined spigot algorithm in the factorial number system; the Champernowne and Copeland--Erd\H{o}s numbers (Propositions~\ref{prop:champernowne} and~\ref{prop:copeland}); and every number whose digits form a morphic sequence (Theorem~\ref{thm:morphic}). More precisely, every morphic sequence, hence every automatic sequence in any base, is a column of a CA started from a finite configuration; this answers questions of Marcovici, Stoll and Tahay~\cite{MST18} and of Tahay~\cite{Tah20}. Whether $\pi\in\RT_b$ remains open.

Finally, Theorem~A implies that GCA numbers have polynomial factor complexity (Proposition~\ref{prop:complexity}), so they are never normal; in particular, the classical constants $\pi$, $e$, $\log2$, which are conjectured to be normal, are conjecturally not GCA numbers. Section~\ref{sec:which} discusses which reals are, and which are not, generated by GCAs and by general CAs; the answers there are partial.

The proof of Theorem~A relies on the decomposition technique for GCAs introduced in~\cite{CDM26} and refined, with normal $F$-invariant subgroups in place of fully invariant ones, in~\cite{CDKM26}. Section~\ref{sec:open} collects conjectures and open problems; among them, whether $\pi$ belongs to $\RT_b$, whether $\RT_b$ is closed under addition, and whether the transcendence results of Section~\ref{sec:transcendence} extend to all output maps and to any number of primes.

\section{Preliminaries}\label{sec:prelim}

Throughout, $\N=\{0,1,2,\dots\}$ and $|X|$ is the cardinality of a finite set $X$. For an integer $k\ge2$ let $\Sigma_k=\{0,1,\dots,k-1\}$. For $n\in\N$, $(n)_k\in\Sigma_k^*$ is the base-$k$ representation of $n$, most significant digit first, with $(0)_k=\varepsilon$ the empty word.

\subsection{Automatic sequences}

\begin{definition}
A \emph{deterministic finite automaton with output} (DFAO) over $\Sigma_k$ is a tuple $M=(S,\Sigma_k,\delta,s_0,\Delta,\tau)$, where $S$ is a finite set of states, $s_0\in S$, $\delta\colon S\times\Sigma_k\to S$ is the transition function, extended to $\delta^*\colon S\times\Sigma_k^*\to S$, $\Delta$ is a finite output alphabet and $\tau\colon S\to\Delta$. A sequence $a=(a_n)_{n\in\N}\in\Delta^\N$ is \emph{$k$-automatic} if there is such an $M$ with $a_n=\tau(\delta^*(s_0,(n)_k))$ for every $n\in\N$.
\end{definition}

The class does not change if digits are read least significant first, or if leading zeros are allowed. Equivalently, $a$ is $k$-automatic if and only if its \emph{$k$-kernel} $\{(a_{k^en+r})_{n\in\N}: e\in\N,\ 0\le r<k^e\}$ is finite~\cite[Thm.~6.6.2]{AS03}. Eventually periodic sequences are $k$-automatic for every $k$; shifts, finite codings, and finite codings of tuples of $k$-automatic sequences are $k$-automatic~\cite{AS03}.

\begin{definition}
An array $a\colon\N^2\to\Delta$ is \emph{$k$-automatic} if there is a DFAO over $\Sigma_k\times\Sigma_k$ such that $a(m,n)=\tau(\delta^*(s_0,w))$, where $w$ is the word of pairs obtained by writing $(m)_k$ and $(n)_k$ with leading zeros to the same length~\cite[Ch.~14]{AS03}.
\end{definition}

Two-dimensional automatic arrays are closed under shifts, finite codings of tuples, and restriction to lines $\{(t,\alpha t+\beta):t\in\N\}$ with $\alpha,\beta\in\N$. A set $X\subseteq\N^r$ definable in Presburger arithmetic $(\N,+)$ is $k$-automatic for every $k\ge2$~\cite{BHMV94}.

\begin{convention}[Shear]\label{conv:shear}
The arrays of interest are indexed by $\N\times\Z$ and are constant outside a cone. Let $a\colon\N\times\Z\to\Delta$, let $o\in\Delta$, and assume $a(t,i)=o$ whenever $|i|>\rho t+r$, for fixed $\rho,r\in\N$. The \emph{shear} of $a$ is the array $a'\colon\N^2\to\Delta$, $a'(t,m)=a(t,m-\rho t-r)$. We say that $a$ is $k$-automatic if $a'$ is. This does not depend on the choice of $\rho$ and $r$: if $\rho'\ge\rho$ and $r'\ge r$, the shear $a''$ obtained with $\rho',r'$ is $a''(t,m)=a'(t,m-(\rho'-\rho)t-(r'-r))$ if $m\ge(\rho'-\rho)t+(r'-r)$ and $a''(t,m)=o$ otherwise, and $k$-automatic arrays are preserved by this transformation, because the $k$-automatic subsets of $\N^2$ are those first-order definable in $(\N,+,V_k)$, where $V_k(n)$ is the largest power of $k$ dividing $n$~\cite{BHMV94}. For definiteness, all arrays compared in the same argument use the same $\rho$ and $r$.
\end{convention}

\subsection{Automatic real numbers}

\begin{definition}
Let $b,k\ge2$. A real number $\xi\in[0,1)$ with base-$b$ expansion $\xi=\sum_{n\ge1}d_nb^{-n}$ ($d_n\in\Sigma_b$, not eventually equal to $b-1$) is \emph{$(k,b)$-automatic} if $(d_n)_{n\ge1}$ is $k$-automatic. More generally, for a bounded $k$-automatic sequence $(a_n)$ of integers, $\sum_na_nb^{-n}$ is called a $k$-automatic number in base $b$.
\end{definition}

If $(a_n)$ is $k$-automatic with values in a finite subset of $\Z$, its generating series $f(z)=\sum_na_nz^n$ is \emph{$k$-Mahler}: there are polynomials $p_0,\dots,p_m$, not all zero, with $\sum_ip_i(z)f(z^{k^i})=0$; see~\cite{AF17,AF26}.

\subsection{Cellular automata and CA-generated reals}

\begin{definition}
Let $A$ be a finite alphabet and $\rho\in\N$. A \emph{cellular automaton} of radius $\rho$ is a map $F\colon A^\Z\to A^\Z$ given by $F(c)_i=\varphi(c_{i-\rho},\dots,c_{i+\rho})$ for a \emph{local rule} $\varphi\colon A^{2\rho+1}\to A$. A state $q\in A$ is \emph{quiescent} if $\varphi(q,\dots,q)=q$. The \emph{space-time diagram} of $F$ from $c\in A^\Z$ is $D(t,i)=F^t(c)_i$, $t\in\N$, $i\in\Z$.
\end{definition}

\begin{definition}[CA-generated reals]\label{def:RT}
Let $F$ be a CA on $A$ with quiescent state $q$, let $s\in A$, and let $c_s\in A^\Z$ be the configuration with $s$ at cell $0$ and $q$ elsewhere; we call $s$ a \emph{seed} (or seed state) and $c_s$ a \emph{seed configuration}. Let $\tau\colon A\to\Sigma_b$ and $T\colon\N\to\N$. Put $d_n=\tau(F^{T(n)}(c_s)_0)$ for $n\ge1$ and $\xi=\sum_{n\ge1}d_nb^{-n}$.
\begin{itemize}
\item $\RT_b$ is the set of reals $\xi$ obtained, for some $F$, $s$ and $\tau$, with $T(n)=n$ (\emph{real time});
\item $\LT_b$ is the set of reals $\xi$ obtained, for some $F$, $s$, $\tau$ and some integer $\lambda\ge1$, with $T(n)=\lambda n$ (\emph{linear time}).
\end{itemize}
For a real number $x$ we write $x\in\RT_b$ if its fractional part belongs to $\RT_b$.
\end{definition}

Clearly $\RT_b\subseteq\LT_b$. By the recoding of~\cite[Prop.~1, Remarks~1 and~3]{MST18}, one may moreover assume $A=\Sigma_b$ and $\tau=\mathrm{id}$ in the real-time case, at the price of a finite initial configuration, in general not of the form $c_s$, instead of a seed. A seed configuration on a quiescent background is no restriction: any finite initial configuration can be written by the seed in time proportional to its length, and a fixed finite prefix of digits can be hard-wired in the local rule.

\subsection{Group cellular automata}

\begin{definition}[\cite{CDM26}]
Let $G$ be a finite group with identity $e$. A \emph{group cellular automaton} (GCA) on $G$ is a CA $F\colon G^\Z\to G^\Z$ which is also an endomorphism of the group $G^\Z$ (componentwise product). A configuration $c\in G^\Z$ is \emph{finite} if $c_i\neq e$ for finitely many $i$.
\end{definition}

By~\cite[Sect.~3.3]{CDM26}, the local rule of a GCA has the form
\begin{equation}\label{eq:localrule}
F(c)_i=\prod_{j\in\Nb}h_j(c_{i+j}),\qquad h_j\in\End(G),\qquad [\Im h_j,\Im h_{j'}]=1\ \ (j\ne j'),
\end{equation}
where $\Nb\subset\Z$ is a finite neighbourhood. We write $f=(h_j)_{j\in\Nb}$ and $\rho=\max_{j\in\Nb}|j|$. Since the images commute, the order of the factors is irrelevant. We say that $f$ is \emph{surjective} if the map $G^\Nb\to G$, $(g_j)\mapsto\prod_jh_j(g_j)$, is onto, i.e.\ $G=\prod_j\Im h_j$.

\begin{definition}[\cite{CDM26,CDKM26}]
A subgroup $H\le G$ is \emph{$F$-invariant} if $h_j(H)\subseteq H$ for every $j\in\Nb$, equivalently $F(H^\Z)\subseteq H^\Z$. If $H$ is normal and $F$-invariant, $F$ induces GCAs
\[
\Fb\colon H^\Z\to H^\Z,\ \Fb(c)=F(c),\qquad \Ft\colon(G/H)^\Z\to(G/H)^\Z,\ \Ft([c])=[F(c)],
\]
where $[g]=gH$ and $[c]_i=[c_i]$. The local rule of $\Ft$ is $(\tilde h_j)$ with $\tilde h_j([g])=[h_j(g)]$.
\end{definition}

\subsection{Elementwise $\ell$-parts}

Let $\ell$ be a prime. Every $g\in G$ factors uniquely as $g=\prod_\ell g_\ell$, where each $g_\ell$ is an $\ell$-element (its order is a power of $\ell$) and the factors commute pairwise; moreover each $g_\ell$ is a power of $g$. Indeed, let $m=\ord(g)=\prod_\ell\ell^{a_\ell}$ and, by the Chinese remainder theorem, let $N_\ell\in\Z$ satisfy $N_\ell\equiv1\pmod{\ell^{a_\ell}}$ and $N_\ell\equiv0\pmod{m/\ell^{a_\ell}}$; then $g_\ell=g^{N_\ell}$ gives such a factorization, and for any such factorization $\ord(g_\ell)=\ell^{a_\ell}$ and $g^{N_\ell}=\prod_{\ell''}g_{\ell''}^{N_\ell}=g_\ell$. We call $g_\ell$ the \emph{$\ell$-part} of $g$ and write $g_{\ell'}=\prod_{\ell''\ne\ell}g_{\ell''}$ for its \emph{$\ell'$-part}. By uniqueness, homomorphisms preserve $\ell$-parts, and the $\ell$-part of a product of pairwise commuting elements is the product of their $\ell$-parts. For an array $D\colon\N\times\Z\to G$, its \emph{elementwise $\ell$-part} is $D^{[\ell]}(t,i)=D(t,i)_\ell$.

\section{Known results}\label{sec:known}

\subsection{Automaticity and algebraicity}

\begin{theorem}[Christol~\cite{Chr79,CKMR80}]\label{thm:christol}
Let $q$ be a power of a prime $p$ and $(a_n)\in\F_q^\N$. The series $\sum_na_nz^n$ is algebraic over $\F_q(z)$ if and only if $(a_n)$ is $p$-automatic.
\end{theorem}

\begin{theorem}[Salon~\cite{Sal87,Sal87b}]\label{thm:salon}
Let $q$ be a power of a prime $p$ and $a\colon\N^2\to\F_q$. The series $\sum_{m,n}a(m,n)z^my^n$ is algebraic over $\F_q(z,y)$ if and only if $a$ is $p$-automatic. The statement extends to $\F_q^r$-valued arrays componentwise.
\end{theorem}

\begin{theorem}[Denef--Lipshitz~\cite{DL87}]
The reduction modulo $p^a$ of the diagonal of a rational power series with integer coefficients is $p$-automatic.
\end{theorem}

\begin{theorem}[Cobham~\cite{Cob69}]\label{thm:cobham}
A sequence which is both $k$-automatic and $k'$-automatic, with $k,k'$ multiplicatively independent, is eventually periodic.
\end{theorem}

\subsection{Transcendence of automatic numbers}

\begin{definition}[\cite{AB07}]
For a finite word $V$ and a real $\omega>1$, $V^\omega$ denotes the prefix of length $\lceil\omega|V|\rceil$ of $VVV\cdots$. A sequence $a$ satisfies \emph{Condition $(\ast)_\omega$} if there are two sequences of finite words $(U_n)_{n\ge1}$ and $(V_n)_{n\ge1}$ such that $U_nV_n^\omega$ is a prefix of $a$ for every $n\ge1$, the sequence $(|U_n|/|V_n|)_{n\ge1}$ is bounded, and the sequence $(|V_n|)_{n\ge1}$ is strictly increasing.
\end{definition}

\begin{theorem}[Adamczewski--Bugeaud~\cite{AB07}]\label{thm:AB}
Let $b\ge2$ and let $(a_n)$ be a sequence over $\Sigma_b$ satisfying Condition $(\ast)_\omega$ for some $\omega>1$. Then $\sum_na_nb^{-n}$ is rational or transcendental. Every automatic sequence satisfies Condition $(\ast)_\omega$ for some $\omega>1$; hence every automatic number is rational or transcendental.
\end{theorem}

\begin{theorem}[Adamczewski--Faverjon~\cite{AF17},~{\cite[Thm.~1.1]{AF26}}]\label{thm:AF}
Let $K\subseteq\Qbar$ be a field. For $1\le i\le r$ let $q_i\ge2$ be an integer, $f_i\in K\{z\}$ a $q_i$-Mahler function and $\alpha_i\in K$ with $0<|\alpha_i|<1$ such that $f_i$ is defined at $\alpha_i$. If $q_1,\dots,q_r$ are pairwise multiplicatively independent, then $f_1(\alpha_1),\dots,f_r(\alpha_r)$ are algebraically independent over $\Qbar$, unless one of them belongs to $K$. For $r=1$: $f_1(\alpha_1)$ is either in $K$ or transcendental.
\end{theorem}

The points $\alpha_i$ in Theorem~\ref{thm:AF} may coincide; this makes it applicable to digit sequences in a common base $b$ with different automaticity parameters.

\begin{theorem}[Liouville; Ridout~\cite{Rid57}]\label{thm:liouville}
If $\alpha$ is real algebraic of degree $d\ge2$, there is $C>0$ with $|\alpha-p/q|\ge Cq^{-d}$ for all $p/q\in\Q$. For every $\varepsilon>0$ and every finite set of primes, $|\alpha-p/q|<q^{-1-\varepsilon}$ has only finitely many solutions with $q$ composed of those primes.
\end{theorem}

\subsection{Linear cellular automata}

Let $p$ be prime and let $F$ be a linear CA on $\F_p^n$, i.e.\ a GCA on $(\Z/p\Z)^n$. It is represented by a matrix $M(x)\in M_n(\F_p[x^{\pm1}])$ acting on configurations written as Laurent series.

\begin{theorem}[\cite{LD93,AvHPS96,AAvHPS97}]\label{thm:linearCA}
The space-time diagram of a linear CA over $\F_p$ from a finite configuration is $p$-automatic (Convention~\ref{conv:shear}).
\end{theorem}

A \emph{linear CA with memory $d$} over a finite field $\F_q$ computes the configuration at time $t+1$ as a fixed $\F_q$-linear combination of shifts of the configurations at times $t,t-1,\dots,t-d+1$; equivalently, it is a linear CA on $\F_q^d$ whose diagram is read on one coordinate.

\begin{theorem}[Rowland--Yassawi~{\cite[Thm.~1.1]{RY15}}]\label{thm:RY}
Let $q$ be a power of the prime $p$. A sequence over $\F_q$ is $p$-automatic if and only if it is a column of the space-time diagram of a linear CA with memory over $\F_q$ whose initial conditions are eventually periodic in both directions.
\end{theorem}

Memory cannot be dispensed with: for instance, the $2$-automatic sequence equal to $1$ at the integers with exactly two binary digits equal to $1$ is not a column of a linear CA over $\F_2$ (with memory $1$) from such initial conditions.

\subsection{Computation with cellular automata}

\begin{theorem}[Fischer~\cite{Fis65}]\label{thm:fischer}
There is a CA started from a single seed whose cell $0$ is in a marked state at time $t$ if and only if $t$ is prime.
\end{theorem}

Hence the \emph{prime constant} $\sum_{p\text{ prime}}2^{-p}$ belongs to $\RT_2$; its digit sequence is not automatic in any base. Mazoyer and Terrier~\cite{MT99} developed a general theory of sequences and functions constructible by signals in this sense; in their terminology, a sequence $(\sigma_n)_{n\ge0}$ over a finite alphabet $\Gamma$ is \emph{Fischer produced} if there are a CA $F$ on an alphabet $A$, a seed configuration $c_s$ as in Definition~\ref{def:RT} and a map $\theta\colon A\to\Gamma$ with $\theta(F^n(c_s)_0)=\sigma_n$ for all $n\ge0$; that is, if it is the column at $0$ of a CA started from a single seed. They showed that an increasing function $f$ is constructible (the cell $0$ is marked exactly at the times $f(n)$) if and only if the unary language $\{a^{f(n)}:n\in\N\}$ is recognized in real time by a CA~\cite[Prop.~12]{MT99}, and that constructible functions are Turing space constructible~\cite[Prop.~13]{MT99}; they asked whether every Turing time constructible increasing function is constructible~\cite[Sect.~7]{MT99}. Marcovici, Stoll and Tahay~\cite{MST18} constructed as columns the characteristic sequences of the values of integer polynomials and the Fibonacci word, showed that auxiliary states can be removed by a binary recoding~\cite[Prop.~1 and Remark~1]{MST18}, and asked whether the binary expansions of $\sqrt2$ and $\pi$, or the Champernowne sequence, are columns of CAs~\cite[Sect.~5, Questions~2 and~3]{MST18}. Dolce and Tahay~\cite{DT22} showed that every Sturmian word with quadratic slope is a column of a CA.

\begin{theorem}[Atrubin~\cite{Atr65}]
There is a one-dimensional iterative array that multiplies two non-negative binary integers in real time: at time $n$ cell $0$ receives the $n$-th binary digits of the two factors, counted from the units digit, and outputs the $n$-th binary digit of the product, counted in the same way.
\end{theorem}

\begin{theorem}[Cole~\cite{Col69}]
Every multitape Turing machine can be simulated in real time by a one-dimensional iterative array.
\end{theorem}

Let $\HS_b$ be the set of reals whose base-$b$ expansion is printed by a multitape Turing machine, the $n$-th digit after at most $n$ steps.

\begin{conjecture}[Hartmanis--Stearns~\cite{HS65}]\label{conj:HS}
No irrational algebraic number belongs to $\HS_b$.
\end{conjecture}

The conjecture is open. Adamczewski, Cassaigne and Le Gonidec~\cite{ACL20} proved that no irrational algebraic number is generated by a deterministic pushdown automaton, and settled the question for multistack machines.

\begin{proposition}\label{prop:HSinRT}
$\Q\cap[0,1)\subseteq\HS_b\subseteq\RT_b$.
\end{proposition}

\begin{proof}[Proof sketch]
Rationals have eventually periodic digits, produced by a finite counter at the seed. For the second inclusion, Cole's simulation keeps the heads of the simulated machine at the origin, storing each tape as two stacks that move towards and away from it; the digit printed at step $n$ is then visible at cell $0$ at time $n+O(1)$. The constant delay is absorbed by speeding up the simulated machine by a constant factor and hard-wiring finitely many initial digits.
\end{proof}

\subsection{Decomposition of group cellular automata}

We recall the facts on GCAs that we use; all of them are from~\cite{CDM26} (one-dimensional case) and~\cite{CDKM26}.

\begin{lemma}[{\cite[Lemma~2]{CDM26}}]\label{lem:imnormal}
If $f=(h_j)$ is surjective, every $\Im h_j$ is a normal subgroup of $G$.
\end{lemma}

\begin{lemma}[{\cite[Lemma~3]{CDM26}}]\label{lem:center}
If $f$ is surjective, then $h_j(Z(G))\subseteq Z(G)$ for every $j$. In particular $Z(G)$ is $F$-invariant.
\end{lemma}

\begin{theorem}[{\cite[Thm.~8]{CDM26}}]
A finite group has no non-trivial proper fully invariant subgroup if and only if it is a direct product of isomorphic simple groups.
\end{theorem}

The decomposition procedure of~\cite{CDM26} repeatedly replaces $(F,G)$ by the two GCAs $(\Ft,G/H)$ and $(\Fb,H)$ for a non-trivial proper fully invariant subgroup $H$, until the groups are direct products of isomorphic simple groups. In~\cite{CDKM26} the same procedure is run with $H$ any non-trivial proper normal $F$-invariant subgroup; the components are then irreducible, each being either $(\Z/p\Z)^n$ or a product $S^m$ of copies of a non-abelian simple group $S$. The procedure preserves injectivity, surjectivity, equicontinuity and sensitivity~\cite{CDM26}, topological transitivity when $H$ is verbal~\cite{CDM26b}, and topological entropy~\cite{CDM26,CDKM26}. For surjective GCAs on products of non-abelian simple groups, \cite[Lemma~9 and Thm.~10]{CDM26} show that the local rule acts as a permutation of the simple factors combined with shifts, so that a power of $F$ acts on each simple factor as a power of the shift; the exponent may depend on the factor, as for $F(x,y)_i=(x_{i-1},y_{i+1})$ on $A_5\times A_5$.

\section{Group cellular automata generate automatic sequences}\label{sec:A}

\subsection{Statement}
We first state the main result of this section and two corollaries. The proof of Theorem~\ref{thm:A} uses the lemmas of the following subsections and is completed in Section~\ref{ssec:proofA}.
\begin{theorem}[Theorem~A]\label{thm:A}
Let $G$ be a finite group, $F$ a GCA on $G$ with local rule $f=(h_j)_{j\in\Nb}$, $c\in G^\Z$ a finite configuration and $D(t,i)=F^t(c)_i$ its space-time diagram. For every prime $\ell$, the elementwise $\ell$-part $D^{[\ell]}$ is an $\ell$-automatic array (Convention~\ref{conv:shear}, with $o=e$).
\end{theorem}

\begin{corollary}\label{cor:columns}
For every $i_0\in\Z$, the column $u_t=F^t(c)_{i_0}$ satisfies $u_t=\prod_\ell u^{[\ell]}_t$, where $\ell$ ranges over the primes dividing $|G|$, the factors commute, and $u^{[\ell]}=((u_t)_\ell)_t$ is $\ell$-automatic. In particular $u$ is a finite coding of a tuple of $\ell$-automatic sequences, one for each prime $\ell$ dividing $|G|$.
\end{corollary}

\begin{proof}
Let $\rho=\max_{j\in\Nb}|j|$ and let $r\in\N$ satisfy $r\ge|i_0|$ and $c_i=e$ for $|i|>r$. Then $D(t,i)=e$ for $|i|>\rho t+r$, and Theorem~\ref{thm:A} says that the shear $a'(t,m)=D^{[\ell]}(t,m-\rho t-r)$ of Convention~\ref{conv:shear}, with these $\rho$, $r$ and $o=e$, is $\ell$-automatic. Now $u^{[\ell]}_t=D^{[\ell]}(t,i_0)=a'(t,\rho t+r+i_0)$, so $u^{[\ell]}$ is the restriction of $a'$ to the line $m=\rho t+(r+i_0)$, with $\rho,r+i_0\in\N$, and restrictions of automatic arrays to such lines are automatic.
\end{proof}

\begin{corollary}\label{cor:effective}
The proof below is constructive: from the multiplication table of $G$, the endomorphisms $h_j$ and $c$, one can compute a DFAO for each $u^{[\ell]}$. Hence it is decidable whether a column is eventually periodic~\cite{Hon86}; see also~\cite[Sect.~5.9]{AS03}.
\end{corollary}

For linear CA over $\Z/p\Z$, Theorem~\ref{thm:A} is Theorem~\ref{thm:linearCA}. The new content is that different primes never interact, even when $G$ is non-abelian and non-nilpotent and the dynamics on a $p$-subgroup is driven by a quotient involving other primes.

\begin{remark}[Infinite initial configurations]\label{rem:infinite}
The finiteness of $c$ is essential. The shift $\sigma(c)_i=c_{i+1}$ is a GCA on every finite group (take $h_1=\mathrm{id}$ and $h_j$ trivial for $j\ne1$). For $G=\Z/b\Z$, with $\tau\colon G\to\Sigma_b$ the obvious bijection, the column at $0$ of $\sigma^t(c)$ is $(c_t)_{t\ge0}$. Hence, with arbitrary initial configurations, a single GCA generates every sequence in $\Sigma_b^\N$, and therefore every real number in $[0,1]$, including non-computable ones; no arithmetic statement is possible. Between finite and arbitrary configurations there are natural intermediate classes.
\begin{itemize}
\item \emph{Arbitrary configurations, one prime at a time.} Encode the sign of the space index as an extra digit. Then $D^{[\ell]}$ is $\ell$-automatic if and only if the row $x=((c_j)_\ell)_{j\in\Z}$ is. Indeed, let $\delta_g$ be the configuration equal to $g$ at cell $0$ and $e$ elsewhere, and $\rho$ the radius. The configurations obtained by applying $F^t$ to the one-point configurations $c_j$ at cell $j$ commute pairwise, since $F^t$ is an endomorphism, and splitting each $c_j$ into its $\ell$- and $\ell'$-parts gives
$D^{[\ell]}(t,i)=\prod_{|j-i|\le\rho t}F^t(\delta_{x_j})_{i-j}$, a product of pairwise commuting factors. By Theorem~\ref{thm:A} applied to the seeds $\delta_g$, for each $h\in G$ the set of $(t,i,j)$ whose factor equals $h$ is $\ell$-automatic, and $D^{[\ell]}(t,i)=\prod_hh^{N_h(t,i)}$, where $N_h(t,i)$ is the number of such $j$ modulo $\ord(h)$; counting modulo a fixed integer over finite fibres preserves automaticity~\cite{KRS04}. The converse is the row $t=0$. Hence Theorem~\ref{thm:A} extends to eventually periodic configurations, and $D^{[\ell]}$ is $\ell$-automatic whenever $c$ is $\ell^a$-automatic.
\item \emph{Configurations automatic in another base.} If $c$ is $k$-automatic with $k$ and $\ell$ multiplicatively independent, $D^{[\ell]}$ combines a kernel that is automatic in one base with an input that is automatic in another; this is a Hadamard-type situation, as in Problem~\ref{prob:hadamard}, and the transcendence of the resulting numbers is open.
\end{itemize}
\end{remark}

\subsection{Reduction to a surjective local rule}

\begin{lemma}\label{lem:eventualimage}
Put $A^{(0)}=G$ and $A^{(m+1)}=\prod_jh_j(A^{(m)})$. Then $(A^{(m)})_m$ is a decreasing sequence of subgroups, $F((A^{(m)})^\Z)\subseteq(A^{(m+1)})^\Z$, and the sequence is constant from some $m_0$ on, equal to $A_\infty$. The restriction $F_\infty$ of $F$ to $A_\infty^\Z$ is a GCA on $A_\infty$ with surjective local rule, and $D(t,\cdot)=F_\infty^{t-m_0}(F^{m_0}(c))$ for $t\ge m_0$.
\end{lemma}

\begin{proof}
$\prod_jh_j(A^{(m)})$ is a subgroup because the factors commute. Clearly $A^{(1)}\subseteq A^{(0)}$, and $A^{(m)}\subseteq A^{(m-1)}$ implies $A^{(m+1)}\subseteq A^{(m)}$. The inclusion $F((A^{(m)})^\Z)\subseteq(A^{(m+1)})^\Z$ follows from~\eqref{eq:localrule}. Since $G$ is finite the sequence stabilizes, and at $A_\infty$ we have $\prod_jh_j(A_\infty)=A_\infty$.
\end{proof}

\subsection{Central extensions by elementary abelian $p$-groups}

In this subsection $p$ is a prime, $H\le Z(G)$ is an $F$-invariant subgroup isomorphic to $(\Z/p\Z)^n$, $Q=G/H$ and $\pi\colon G\to Q$ is the projection. We write $H$ additively when convenient.

\begin{lemma}\label{lem:lifts}
\begin{enumerate}[label=\textup{(\arabic*)}]
\item For every $p'$-element $a\in Q$ there is a unique $p'$-element $\sigma'(a)\in G$ with $\pi(\sigma'(a))=a$.
\item If $x,y\in G$, $\pi(x)$ and $\pi(y)$ commute, and $y$ is a $p'$-element, then $xy=yx$.
\item If $h\in\End(G)$ satisfies $h(H)\subseteq H$ and $\tilde h$ is the induced endomorphism of $Q$, then $h(\sigma'(a))=\sigma'(\tilde h(a))$ for every $p'$-element $a\in Q$.
\item If $a_1,\dots,a_r\in Q$ are pairwise commuting $p'$-elements, then $\prod_i\sigma'(a_i)=\sigma'(\prod_ia_i)$.
\item Every lift of a $p$-element of $Q$ is a $p$-element of $G$.
\end{enumerate}
\end{lemma}

\begin{proof}
(1) Let $g$ be a lift of $a$ and $m$ the order of $a$; then $\gcd(m,p)=1$ and $g^m\in H$. The map $z\mapsto z^m$ is an automorphism of $H$, so there is a unique $z\in H$ with $z^m=g^{-m}$; as $z$ is central, $(gz)^m=e$ and $gz$ is a $p'$-lift. If $g'$ is any $p'$-lift, then $g'^m\in H$ is a $p'$-element of a $p$-group, so $g'^m=e$; two $p'$-lifts $g'$ and $g'z'$ ($z'\in H$) then satisfy $z'^m=e$, hence $z'=e$.
(2) The commutator $\gamma=[x,y]$ lies in $H\subseteq Z(G)$. For central $\gamma$ one has $[x,y^k]=\gamma^k$ for all $k$; taking $k=\ord(y)$, which is prime to $p$, gives $\gamma^k=e$ and thus $\gamma=e$.
(3) $h(\sigma'(a))$ is a $p'$-element and $\pi(h(\sigma'(a)))=\tilde h(a)$; apply uniqueness in~(1).
(4) By~(2) the lifts commute pairwise, so their product is a $p'$-element lifting $\prod_ia_i$; apply~(1).
(5) If $b^{p^r}=e$ and $\pi(g)=b$, then $g^{p^r}\in H$, a $p$-group.
\end{proof}

Fix, for every $p$-element $b\in Q$, a lift $g_p(b)\in G$ with $g_p(e)=e$; by Lemma~\ref{lem:lifts}(5) it is a $p$-element. Define the section $\sigma\colon Q\to G$ by
\begin{equation}\label{eq:section}
\sigma(a)=g_p(a_p)\,\sigma'(a_{p'})\qquad(a\in Q).
\end{equation}
By Lemma~\ref{lem:lifts}(2) the two factors commute, so $\sigma(a)_p=g_p(a_p)$ and $\sigma(a)_{p'}=\sigma'(a_{p'})$; moreover $\sigma(a)_\ell=\sigma'(a_\ell)$ for every prime $\ell\ne p$, since $\sigma'(a_{p'})_\ell$ is a $p'$-element lifting $a_\ell$. Also $\sigma(e)=e$. We apply $\sigma$ cellwise to configurations.
The name of the next lemma refers to Duhamel's principle~\cite{Eva10}: if $L$ is linear, the solution of $x_{s+1}=Lx_s+f_s$ is $x_t=L^tx_0+\sum_{s=0}^{t-1}L^{t-1-s}f_s$. In Lemma~\ref{lem:duhamel} the linear map is $\Fb$ on $H^\Z$, the forcing term $\kappa(\Ft^{\,s}\tilde c)$ comes from the quotient dynamics, and the result is multiplied by the lift $\sigma(\Ft^{\,t}\tilde c)$.
\begin{lemma}[Twisted Duhamel  formula]\label{lem:duhamel}
Define $\kappa\colon Q^\Z\to H^\Z$ by $\kappa(y)=\sigma(\Ft(y))^{-1}F(\sigma(y))$. Then $\kappa(y)_i$ depends only on $(y_{i+j})_{j\in\Nb}$, and $\kappa(y)_i=e$ if $y_{i+j}=e$ for all $j\in\Nb$. For a finite $c\in G^\Z$ put $\tilde c=[c]$ and $h=\sigma(\tilde c)^{-1}c\in H^\Z$, which is finite. Then, for every $t\in\N$,
\[
F^t(c)=\sigma\big(\Ft^{\,t}\tilde c\big)\cdot P_t\cdot\Fb^{\,t}(h),\qquad
P_t=\sum_{s=0}^{t-1}\Fb^{\,t-1-s}\big(\kappa(\Ft^{\,s}\tilde c)\big)\in H^\Z .
\]
\end{lemma}

\begin{proof}
$\kappa(y)\in H^\Z$ because $\sigma(\Ft(y))$ and $F(\sigma(y))$ have the same image in $Q^\Z$; the other two properties follow from~\eqref{eq:localrule} and $\sigma(e)=e$. We show $F^t(\sigma(\tilde c))=\sigma(\Ft^{\,t}\tilde c)P_t$ by induction on $t$, the case $t=0$ being trivial. Since $F$ is an endomorphism and $P_t$ is central,
\[
F^{t+1}(\sigma\tilde c)=F\big(\sigma(\Ft^{\,t}\tilde c)\big)F(P_t)
=\sigma(\Ft^{\,t+1}\tilde c)\,\kappa(\Ft^{\,t}\tilde c)\,\Fb(P_t)
=\sigma(\Ft^{\,t+1}\tilde c)\,P_{t+1}.
\]
Finally $F^t(c)=F^t(\sigma(\tilde c))F^t(h)=F^t(\sigma(\tilde c))\Fb^{\,t}(h)$.
\end{proof}

\begin{lemma}[The twist sees only $p$-parts]\label{lem:twist}
For $y\in Q^\Z$ and $i\in\Z$, $\kappa(y)_i$ is a function of $((y_{i+j})_p)_{j\in\Nb}$ only.
\end{lemma}

\begin{proof}
Put $a_j=y_{i+j}$ and $b_j=\tilde h_j(a_j)$. The $b_j$ commute pairwise, $b_{j,p}=\tilde h_j(a_{j,p})$ and $b_{j,p'}=\tilde h_j(a_{j,p'})$. By Lemma~\ref{lem:lifts}(3),
\[
h_j(\sigma(a_j))=h_j\big(g_p(a_{j,p})\big)\sigma'(b_{j,p'})=g_p(b_{j,p})\,\zeta_j\,\sigma'(b_{j,p'}),\qquad
\zeta_j:=g_p(b_{j,p})^{-1}h_j\big(g_p(a_{j,p})\big)\in H,
\]
and $\zeta_j$ depends only on $a_{j,p}$. By Lemma~\ref{lem:lifts}(2), every $\sigma'(b_{j,p'})$ commutes with every $g_p(b_{j',p})$, and the $\zeta_j$ are central. Using Lemma~\ref{lem:lifts}(4),
\[
F(\sigma y)_i=\Big(\prod_jg_p(b_{j,p})\Big)\,\sigma'\Big(\prod_jb_{j,p'}\Big)\prod_j\zeta_j .
\]
Now $\Ft(y)_i=b:=\prod_jb_j$, with $b_p=\prod_jb_{j,p}$ and $b_{p'}=\prod_jb_{j,p'}$, so $\sigma(b)=g_p(b_p)\sigma'(b_{p'})$. The element $\beta=g_p(b_p)^{-1}\prod_jg_p(b_{j,p})$ lies in $H$, hence is central, and
\[
\kappa(y)_i=\sigma'(b_{p'})^{-1}\,\beta\,\sigma'(b_{p'})\prod_j\zeta_j=\beta\prod_j\zeta_j,
\]
which depends only on $(a_{j,p})_j$.
\end{proof}

\begin{proposition}[Central step]\label{prop:central}
If the conclusion of Theorem~\ref{thm:A} holds for $\Ft$ on $Q$ and the finite configuration $\tilde c$, then it holds for $F$ on $G$ and $c$.
\end{proposition}

\begin{proof}
Let $\rho=\max_{j\in\Nb}|j|$ and choose $r\in\N$ such that every array below is trivial (equal to $e$, or to $0$ in $H$) outside $|i|\le\rho t+r$; such an $r$ exists because $c$ is finite and, by~\eqref{eq:localrule} and Lemma~\ref{lem:duhamel}, the supports grow by at most $\rho$ per step. By Lemma~\ref{lem:duhamel}, $D(t,i)=\sigma(\widetilde D(t,i))\,\eta(t,i)$, where $\widetilde D$ is the diagram of $\Ft$ from $\tilde c$ and $\eta(t,\cdot)=P_t\,\Fb^{\,t}(h)\in H^\Z$.

(i) The diagram $\overline D(t,\cdot)=\Fb^{\,t}(h)$ of the linear CA $\Fb$ on $H\cong\F_p^n$ is $p$-automatic by Theorem~\ref{thm:linearCA}.

(ii) By Lemma~\ref{lem:twist}, $K(s,i):=\kappa(\Ft^{\,s}\tilde c)_i=\Phi\big((\widetilde D^{[p]}(s,i+j))_{j\in\Nb}\big)$ for a fixed map $\Phi$. By hypothesis $\widetilde D^{[p]}$ is $p$-automatic, hence so is $K$. Let $\overline M(x)\in M_n(\F_p[x^{\pm1}])$ represent $\Fb$, and for an array $a$ let $a'(z,y)=\sum_{t,m}a(t,m-\rho t-r)z^ty^m$ be the series of its shear. Then
\[
P'(z,y)=z\,y^{\rho}\big(I-z\,y^{\rho}\,\overline M(y)\big)^{-1}K'(z,y),
\]
where $y^\rho\overline M(y)$ has polynomial entries. By Theorem~\ref{thm:salon}, $K'$ is algebraic over $\F_p(z,y)$; hence so is $P'$, and $P$ is $p$-automatic. Thus $\eta$ is $p$-automatic.

(iii) Since $\eta$ is a central $p$-element, $D^{[p]}(t,i)=g_p(\widetilde D^{[p]}(t,i))\,\eta(t,i)$, a finite coding of $p$-automatic arrays. For $\ell\ne p$, $D^{[\ell]}(t,i)=\sigma(\widetilde D(t,i))_\ell=\sigma'(\widetilde D^{[\ell]}(t,i))$, a coding of an $\ell$-automatic array.
\end{proof}

\subsection{Centerless groups}

\begin{lemma}\label{lem:directproduct}
If $Z(G)=1$ and $f$ is surjective, then $G=\times_{j\in\Nb'}A_j$, where $A_j=\Im h_j$ and $\Nb'=\{j\in\Nb:A_j\ne1\}$.
\end{lemma}

\begin{proof}
Each $A_j$ is normal (Lemma~\ref{lem:imnormal}), the $A_j$ commute pairwise and generate $G$. An element of $A_j\cap\prod_{j'\ne j}A_{j'}$ centralizes $A_j$ and every $A_{j'}$, hence lies in $Z(G)=1$.
\end{proof}

When $Z(G)=1$, the decomposition of $G$ into directly indecomposable factors is unique as a set of subgroups, and every normal direct factor is a product of some of them (by the Krull--Remak--Schmidt theorem~\cite[3.3.8]{Rob96}, two such decompositions differ by a central automorphism, which is the identity when $Z(G)=1$). Let $G=M_1\times\dots\times M_R$ be this decomposition and $\pi_u\colon G\to M_u$ the projections.

\begin{lemma}[Particles]\label{lem:particles}
If $Z(G)=1$ and $f$ is surjective, there are maps $s\colon\{1,\dots,R\}\to\{1,\dots,R\}$, $\nu\colon\{1,\dots,R\}\to\Nb$ and surjective homomorphisms $\psi_u\colon M_{s(u)}\to M_u$ such that, for all $y\in G^\Z$ and $i\in\Z$,
\[
\pi_u\big(F(y)_i\big)=\psi_u\Big(\pi_{s(u)}\big(y_{i+\nu(u)}\big)\Big).
\]
\end{lemma}

\begin{proof}
By Lemma~\ref{lem:directproduct}, each $A_j$ is a normal direct factor, hence a product of some $M_u$. For every $w\in\{1,\dots,R\}$, $h_j(M_w)$ is normal in $h_j(G)=A_j$; these subgroups commute pairwise and generate $A_j$, and $Z(A_j)\subseteq Z(G)=1$. As in Lemma~\ref{lem:directproduct}, $A_j=\times_wh_j(M_w)$. Hence $G=\times_{j\in\Nb'}\times_wh_j(M_w)$, each $h_j(M_w)$ is a normal direct factor of $G$, hence a product of some $M_u$, and by uniqueness every $M_u$ is contained in exactly one of the subgroups $h_j(M_w)$; call it $h_{j(u)}(M_{s(u)})$. Then $\pi_u\circ h_j$ is trivial for $j\ne j(u)$, and $\pi_u\circ h_{j(u)}$ is trivial on every $M_w$ with $w\ne s(u)$. Put $\nu(u)=j(u)$ and $\psi_u=\pi_u\circ h_{j(u)}|_{M_{s(u)}}$.
\end{proof}

\begin{proposition}\label{prop:centerless}
If $Z(G)=1$ and $f$ is surjective, then for every finite $c$ and every prime $\ell$ the array $D^{[\ell]}$ is $k$-automatic for every $k\ge2$; in particular it is $\ell$-automatic.
\end{proposition}

\begin{proof}
Iterating Lemma~\ref{lem:particles},
\begin{gather*}
\pi_u\big(D(t,i)\big)=\Psi_{u,t}\Big(\pi_{s^t(u)}\big(c_{\,i+X_u(t)}\big)\Big),\qquad\text{where}\\
X_u(t)=\sum_{m=0}^{t-1}\nu\big(s^m(u)\big),\qquad
\Psi_{u,t}=\psi_u\circ\psi_{s(u)}\circ\dots\circ\psi_{s^{t-1}(u)}.
\end{gather*}
The orbit $(s^m(u))_m$ is eventually periodic. Writing $t=a_u+qb_u+v$ with preperiod $a_u$, period $b_u$ and $0\le v<b_u$, the offset $X_u(t)$ is affine in $q$ for fixed $v$, and $\Psi_{u,t}$ is a fixed map composed with the $q$-th power of a fixed endomorphism of $M_{s^{a_u}(u)}$, hence eventually periodic in $q$. Since $c$ is finite, each set $\{(t,m)\in\N^2:\pi_u(D(t,m-\rho t-r))=g\}$ is a finite Boolean combination of sets defined by linear equations and congruences, i.e.\ Presburger-definable, hence $k$-automatic for every $k$~\cite{BHMV94}. Finally $D^{[\ell]}(t,i)=\prod_u\pi_u(D(t,i))_\ell$ is a finite coding of these arrays.
\end{proof}

\subsection{Proof of Theorem~\ref{thm:A}}\label{ssec:proofA}

We argue by strong induction on $|G|$; the trivial group is clear. Let $F$ and $c$ be given.
\begin{itemize}
\item If $f$ is not surjective, Lemma~\ref{lem:eventualimage} gives a proper subgroup $A_\infty<G$ such that, from time $m_0$ on, $D$ is the diagram of $F_\infty$ from the finite configuration $F^{m_0}(c)$. By induction its $\ell$-parts are $\ell$-automatic, and adding finitely many rows preserves automaticity.
\item If $f$ is surjective and $Z(G)=1$, apply Proposition~\ref{prop:centerless}.
\item If $f$ is surjective and $Z(G)\ne1$, pick a prime $p$ dividing $|Z(G)|$ and let $H=\{z\in Z(G):z^p=e\}$. It is a non-trivial central subgroup isomorphic to $(\Z/p\Z)^n$, and it is $F$-invariant because $h_j(Z(G))\subseteq Z(G)$ (Lemma~\ref{lem:center}) and endomorphisms preserve the relation $z^p=e$. By induction Theorem~\ref{thm:A} holds for $\Ft$ on $G/H$, and Proposition~\ref{prop:central} gives it for $F$.\qed
\end{itemize}

\begin{remark}
The recursion is an instance of the decomposition of~\cite{CDKM26}: each step quotients by a normal $F$-invariant subgroup, here $H=\Omega_1(Z(G)_p)$, and the abelian irreducible components $(\Z/p\Z)^n$ appear as the layers $H$. Two ingredients are new with respect to the preservation results of~\cite{CDM26,CDKM26}. First, the passage to the eventual image, which makes the center $F$-invariant (Lemma~\ref{lem:center}). Second, Lemmas~\ref{lem:duhamel} and~\ref{lem:twist}: for digit sequences one must control the cross term $P_t$, and the section~\eqref{eq:section} makes it depend only on the $p$-parts of the quotient diagram. With an arbitrary section, $P_t$ would be the convolution of a $p$-linear kernel with a forcing depending on other primes, and automaticity could fail.
\end{remark}

\section{Transcendence of numbers generated by GCAs}\label{sec:transcendence}

Throughout this section $F$ is a GCA on a finite group $G$, $c$ is a finite configuration, $u_t=F^t(c)_{i_0}$ is a column, $\tau\colon G\to\Sigma_b$ is an output map, and
\[
\xi=\sum_{t\ge0}\tau(u_t)\,b^{-t-1}.
\]
By Corollary~\ref{cor:columns}, $u_t=\prod_\ell u^{[\ell]}_t$ with $u^{[\ell]}$ $\ell$-automatic. Let $\cP'$ be the set of primes $\ell$ for which $u^{[\ell]}$ is not eventually periodic. If $|\cP'|\le1$, then $u$ is automatic and $\xi$ is rational or transcendental by Theorem~\ref{thm:AB}. The interesting case is $|\cP'|\ge2$: then $u$ is not automatic in any base (Theorem~\ref{thm:cobham}), and Theorem~\ref{thm:AB} does not apply directly.

\subsection{Separable output maps}

Call $\tau$ \emph{separable} if there are maps $\tau_\ell$ from the $\ell$-elements of $G$ to $\Z$ with $\tau(g)=\sum_\ell\tau_\ell(g_\ell)$ for all $g\in G$.

\begin{theorem}\label{thm:separable}
If $\tau$ is separable, then $\xi$ is rational or transcendental, for every finite group $G$, every GCA $F$ and every finite $c$. Moreover $\xi$ is rational if and only if each $\xi_\ell=\sum_t\tau_\ell(u^{[\ell]}_t)b^{-t-1}$ is rational, and this is decidable.
\end{theorem}

\begin{proof}
We have $\xi=\sum_\ell\xi_\ell$ and $\xi_\ell=b^{-1}f_\ell(1/b)$, where $f_\ell(z)=\sum_t\tau_\ell(u^{[\ell]}_t)z^t$ is $\ell$-Mahler, its coefficients forming an $\ell$-automatic integer sequence. By Theorem~\ref{thm:AF} with $r=1$ and $K=\Q$, each $\xi_\ell$ is rational or transcendental. Let $L$ be the set of $\ell$ with $\xi_\ell\notin\Q$. The primes in $L$ are pairwise multiplicatively independent, so by Theorem~\ref{thm:AF}, applied with all $\alpha_\ell=1/b$, the numbers $\xi_\ell$, $\ell\in L$, are algebraically independent over $\Qbar$. If $L\neq\emptyset$, $\xi$ is a rational number plus a sum of algebraically independent transcendental numbers, hence transcendental. Decidability follows from the effective version of Mahler's method~\cite{AF18} and Corollary~\ref{cor:effective}.
\end{proof}

\begin{example}
For $G=\Z/6\Z$, the mixed-radix encoding $\tau(g)=3(g\bmod 2)+(g\bmod 3)$ is a bijection onto $\Sigma_6$ and is separable, since $g_2$ and $g_3$ determine $g\bmod2$ and $g\bmod3$. Hence, for every linear CA over $\Z/6\Z$ and every finite $c$, the base-$6$ number with digits $\tau(u_t)$ is rational or transcendental. The natural encoding $\tau(g)=g\in\{0,\dots,5\}$ is not separable, because of carries.
\end{example}

\subsection{Arbitrary output maps: a stammering lemma}

Following~\cite{AB07}, a sequence satisfying Condition~$(\ast)_\omega$ for some $\omega>1$ is called \emph{stammering}: it has infinitely many prefixes ending with a repetition $V_n^\omega$ of words of increasing length. Lemma~\ref{lem:stammering} gives a sufficient condition for this property.

\begin{lemma}\label{lem:stammering}
Let $v\in\Delta_1^\N$ and let $w\in\Delta_2^\N$ be $q$-automatic, generated by a DFAO reading most significant digit first, with state set $S$. Assume there are $\gamma>0$, $\pi\ge1$ and an infinite set $\mathcal A\subseteq\N$ such that, for every $A\in\mathcal A$, $v_{t+\pi}=v_t$ whenever $A\le t<t+\pi<(1+\gamma)A$. Then, for every $\varphi\colon\Delta_1\times\Delta_2\to\Sigma_b$, the sequence $(\varphi(v_t,w_t))_t$ satisfies Condition $(\ast)_\omega$ with $\omega=1+1/(|S|\pi)$. Consequently $\sum_t\varphi(v_t,w_t)b^{-t-1}$ is rational or transcendental.
\end{lemma}

\begin{proof}
Put $a_t=\varphi(v_t,w_t)$ and $\kappa=|S|\pi$. For $A\in\mathcal A$, let $r$ be maximal with $(\kappa+2)q^r\le\gamma A$; then $q^r>\gamma A/(q(\kappa+2))$, which tends to infinity with $A$. Let $k_0=\lceil A/q^r\rceil$ and $B_k=[kq^r,(k+1)q^r)$ for $k_0\le k\le k_0+\kappa$; these blocks lie in $[A,(1+\gamma)A)$.

For $k\ge1$ and $0\le s<q^r$, the base-$q$ word of $kq^r+s$ is $(k)_q$ followed by $s$ written with exactly $r$ digits. Hence the restriction of $w$ to $B_k$ depends only on the state $\delta^*(s_0,(k)_q)$. Among the $\kappa+1$ indices $k_0,\dots,k_0+\kappa$ there are $k<k'$ with the same state and the same residue modulo $\pi$. Then $w_{kq^r+s}=w_{k'q^r+s}$ and, by the periodicity of $v$ on the window, $v_{kq^r+s}=v_{k'q^r+s}$ for $0\le s<q^r$.

Let $U=a_0\cdots a_{kq^r-1}$ and $V=a_{kq^r}\cdots a_{k'q^r-1}$. Then $UV^\omega$ is a prefix of $a$ with $\omega\ge1+q^r/|V|\ge1+1/\kappa$, $|U|/|V|\le k\le q(\kappa+2)/\gamma+\kappa+1$, and $|V|\ge q^r\to\infty$. Passing to a subsequence of $\mathcal A$ makes $|V|$ strictly increasing, and Theorem~\ref{thm:AB} applies.
\end{proof}

\begin{definition}
A $p$-automatic sequence $v$ has a \emph{vanishing window} if there are $m\ge1$, $j\ge0$ and a symbol $o$ such that $v_{mp^n+s}=o$ for all $n\ge j$ and $0\le s<p^{n-j}$.
\end{definition}

Given a DFAO for $v$, this property is decidable: it says that some state reached from $s_0$ by a word $(m)_p0^j$, with $m\ge1$, reaches only states with output $o$.

\begin{theorem}[Theorem~B]\label{thm:B}
Assume $|\cP'|\le3$ and that, for all $\ell\in\cP'$ except at most one, $u^{[\ell]}$ has a vanishing window. Then $\xi$ is rational or transcendental. If $\tau$ is injective, $\xi$ is rational if and only if $\cP'=\emptyset$, which is decidable.
\end{theorem}

\begin{proof}
The case $|\cP'|\le1$ was discussed above. Let $\pi_0$ be a common eventual period of the eventually periodic components.

Case $|\cP'|=2$, say $\cP'=\{p,q\}$ with $u^{[p]}$ having a vanishing window $(m,j)$. Let $v$ be the tuple of all components except $u^{[q]}$, and $w=u^{[q]}$. On the windows $[mp^n,mp^n+p^{n-j})$, with $n$ large, $v$ is $\pi_0$-periodic, so Lemma~\ref{lem:stammering} applies with $\gamma=1/(mp^j)$. Since $\tau(u_t)$ is a function of $(v_t,w_t)$, we conclude.

Case $|\cP'|=3$, say $\cP'=\{p_1,p_2,q\}$, with vanishing windows $(m_i,j_i)$ for $u^{[p_i]}$, $i=1,2$. Put $\gamma_i=1/(m_ip_i^{j_i})$ and $\varepsilon_i=\log(1+\gamma_i)$. In logarithmic scale the windows are the intervals $[\log m_i+n_i\log p_i,\ \log m_i+n_i\log p_i+\varepsilon_i)$. Since $\log p_1/\log p_2$ is irrational, the set $\{n_1\log p_1-n_2\log p_2:n_1,n_2\in\N\}$ is dense in $\R$, with $n_1$ unbounded in every interval. Hence there are infinitely many $(n_1,n_2)$ for which the two windows overlap on an interval $[A,(1+\gamma)A)$ with $\gamma=e^{\min(\varepsilon_1,\varepsilon_2/2)}-1$ and $A\to\infty$. On such intervals all components other than $u^{[q]}$ are $\pi_0$-periodic, and Lemma~\ref{lem:stammering} applies.

If $\tau$ is injective, the digits are eventually periodic if and only if $u$ is, if and only if every $u^{[\ell]}$ is; this is decidable by Corollary~\ref{cor:effective}.
\end{proof}

\subsection{Linear CA over $\Z/m\Z$}

Let $m\ge2$ and $F(c)_i=\sum_{|j|\le\rho}\lambda_jc_{i+j}$ with $\lambda_j\in\Z/m\Z$. Put $P(x)=\sum_j\lambda_jx^{-j}$, so that $F^t(c)$ corresponds to $P^tC$ with $C(x)=\sum_ic_ix^i$. For a prime $p$ with $p\,\|\,m$ (i.e.\ $p\mid m$ and $p^2\nmid m$), $u^{[p]}$ corresponds to the column of the reduction of $F$ modulo $p$. Let $a^{(p)}_n=[x^0]P(x)^n\bmod p$.

\begin{proposition}\label{prop:linearwindows}
Let $p\,\|\,m$.
\begin{enumerate}[label=\textup{(\arabic*)}]
\item If $a^{(p)}_n=0$ for some $n\ge1$, then $u^{[p]}$ has a vanishing window, for every finite $c$.
\item If the reduction of $P$ modulo $p$ involves only non-negative, or only non-positive, powers of $x$, then $u^{[p]}$ is eventually periodic.
\item If $\rho=1$, then $a^{(p)}_n=\prod_ia^{(p)}_{n_i}$, where $n=\sum_in_ip^i$ is the base-$p$ expansion of $n$. Hence~(1) applies if and only if $a^{(p)}_k=0$ for some $1\le k\le p-1$.
\end{enumerate}
\end{proposition}

\begin{proof}
(1) Modulo $p$, $P(x)^{np^r}=P^n(x^{p^r})$ by the Frobenius endomorphism. If $c$ is supported in $[-e,e]$ and $s\rho+e<p^r$, only the constant term of $P^n(x^{p^r})$ contributes to $[x^0]P^{np^r+s}C$, so $u^{[p]}_{np^r+s}=a^{(p)}_nu^{[p]}_s=0$. Choose $J$ with $p^J>2\rho$; for $r$ large and $s<p^{r-J}$ the condition $s\rho+e<p^r$ holds.
(2) Say only non-negative powers occur. For each $k$, $[x^k]P^t\bmod p$ is determined by the image of $P^t$ in the finite ring $\F_p[x]/(x^{k+1})$, where the powers of $P$ are eventually periodic; only finitely many $k$ contribute to the column since $c$ is finite. The other case is symmetric.
(3) By Frobenius, $[x^0]P^n=[x^0]\prod_iP^{n_i}(x^{p^i})$. The exponents of $P^{n_i}$ lie in $[-(p-1),p-1]$, and $\sum_ie_ip^i=0$ with $|e_i|\le p-1$ forces all $e_i=0$.
\end{proof}

\begin{corollary}\label{cor:Z6}
Let $m=6$, $\rho=1$, and write the rule as $(\lambda_{-1},\lambda_0,\lambda_1)\in(\Z/6\Z)^3$. For every finite $c$, every column and every output map $\tau$, the number $\xi$ is rational or transcendental, except possibly for the four rules $(1,1,5)$, $(5,1,1)$, $(1,5,5)$, $(5,5,1)$.
\end{corollary}

\begin{proof}
Modulo $2$, $a^{(2)}_1=\lambda_0$. Modulo $3$, $a^{(3)}_1=\lambda_0$ and $a^{(3)}_2=\lambda_0^2+2\lambda_{-1}\lambda_1$; for $\lambda_0\not\equiv0$ the condition $a^{(3)}_2\equiv0$ means $\lambda_{-1}\lambda_1\equiv1\pmod3$. By Proposition~\ref{prop:linearwindows} and Theorem~\ref{thm:B}, the conclusion holds unless both reductions are two-sided without vanishing coefficients, i.e.\ $\lambda_0$ is odd and prime to $3$, $\lambda_{\pm1}$ are odd and prime to $3$, and $\lambda_{-1}\lambda_1\equiv2\pmod3$. This leaves the four listed rules.
\end{proof}

For instance, the additive rule $c'_i=c_{i-1}+c_i+c_{i+1}\bmod6$ is covered through the vanishing coefficient $a^{(3)}_2=3\equiv0$.

\begin{remark}\label{rem:numerics}
For the exceptional rule $(1,1,5)$ and a random finite $c$, we searched the first $4000$ terms of the column for prefixes $UV^\omega$ with $|V|\ge50$ and $|U|\le3|V|$. We found none with $\omega\ge5/4$, and the best $\omega$ decreased as $|V|$ grew. This suggests that the column does not satisfy Condition $(\ast)_\omega$, so that a different method is needed (Section~\ref{sec:open}).
\end{remark}

\subsection{An explicit example}

For $t\in\N$ let $T_t=[x^{t+1}](1+x+x^2)^t$ (the trinomial coefficients $0,1,2,6,16,45,126,\dots$), and put
\[
\xi_T=\sum_{t\ge0}(T_t\bmod 6)\,6^{-t-1}=(0.0120430323420100\cdots)_6,
\]
where $T_t\bmod6\in\{0,\dots,5\}$.

\begin{theorem}\label{thm:trinomial}
$\xi_T$ is transcendental.
\end{theorem}

\begin{proof}
Let $F$ be the GCA $F(c)_i=c_{i-1}+c_i+c_{i+1}$ on $\Z/6\Z$, so that $P(x)=x^{-1}+1+x$ in the notation of Section~\ref{sec:transcendence}, and let $c$ be the configuration with $c_{-1}=1$ and $c_i=0$ otherwise, i.e.\ $C(x)=x^{-1}$. Then
\[
u_t=F^t(c)_0=[x^0]\,P(x)^tx^{-1}=[x^1]\,P(x)^t=[x^{t+1}](1+x+x^2)^t=T_t \bmod 6 ,
\]
and $\xi_T$ is the number of Section~\ref{sec:transcendence} with $b=6$ and $\tau$ the bijection $\Z/6\Z\to\Sigma_6$, $g\mapsto g$.

\emph{Step 1: $u^{[2]}$ is not eventually periodic.} In $\Z/6\Z$ the $2$-part of $g$ is $3g$, so $u^{[2]}$ determines and is determined by $(T_t\bmod2)_t$. Work in $\F_2[x^{\pm1}]$ and put $a(t)=[x^1]P^t$ and $\gamma(t)=[x^0]P^t$. Since $P^{2t}=P(x^2)^t$ has only even exponents, $a(2t)=0$ and $\gamma(2t)=\gamma(t)$. Since $P^{2t+1}=P(x^2)^t(x^{-1}+1+x)$, we get $a(2t+1)=[x^2]P(x^2)^t+[x^0]P(x^2)^t=a(t)+\gamma(t)$ and $\gamma(2t+1)=\gamma(t)$. As $\gamma(0)=1$, we have $\gamma\equiv1$, hence $a(2t)=0$, $a(2t+1)=a(t)+1$ and $a(0)=0$. By induction,
\[
T_t\equiv a(t)\equiv v_2(t+1)\pmod 2,
\]
where $v_2$ is the $2$-adic valuation. Suppose $a(t+M)=a(t)$ for all $t\ge t_0$, with $M\ge1$; then also $a(t+ML)=a(t)$ for all $L\ge1$. Write $M=2^rq$ with $q$ odd, choose $m\ge r$ with $2^m>t_0+1$ and $L'\ge1$ with $qL'\equiv1\pmod4$, and put $t=2^m-1$ and $L=2^{m-r}L'$. Then $t+ML+1=2^m(1+qL')$ with $1+qL'\equiv2\pmod4$, so $v_2(t+ML+1)=m+1\ne m=v_2(t+1)$, a contradiction. Hence $u^{[2]}$ is not eventually periodic. In particular $u$ is not eventually periodic and, $\tau$ being injective, $\xi_T\notin\Q$.

\emph{Step 2: $u^{[3]}$ has a vanishing window.} Modulo $3$, $a^{(3)}_2=[x^0]P^2=3\equiv0$, and Proposition~\ref{prop:linearwindows}(1) applies.

\emph{Step 3.} The set $\cP'$ of Section~\ref{sec:transcendence} satisfies $\{2\}\subseteq\cP'\subseteq\{2,3\}$. If $\cP'=\{2\}$, then $u$ is $2$-automatic and $\xi_T$ is rational or transcendental by Theorem~\ref{thm:AB}. If $\cP'=\{2,3\}$, Theorem~\ref{thm:B} applies by Step~2. In both cases $\xi_T$ is rational or transcendental, hence transcendental by Step~1.
\end{proof}

\begin{remark}
The output map $g\mapsto g$ is not separable: from $\tau(g)=\tau_2(g_2)+\tau_3(g_3)$ one would get $\tau(1)=\tau(3)+\tau(4)-\tau(0)=7$. Hence Theorem~\ref{thm:separable} does not apply. In the first $6000$ terms, $u^{[3]}$ has no eventual period below $1000$. If $u^{[3]}$ is not eventually periodic, the digit sequence of $\xi_T$ is not automatic in any base (Theorem~\ref{thm:cobham}), and the transcendence of $\xi_T$ follows neither from~\cite{AB07} nor from~\cite{AF26}.
\end{remark}

\begin{corollary}
Let $(\lambda_{-1},\lambda_0,\lambda_1)$ be one of the $212$ radius-$1$ rules over $\Z/6\Z$ covered by Corollary~\ref{cor:Z6}, let $c$ be finite and let $\tau$ be injective. Then $\xi$ is transcendental if and only if the column $u$ is not eventually periodic, and this is decidable.
\end{corollary}

\begin{proof}
Combine Corollary~\ref{cor:Z6}, the fact that $\xi\in\Q$ if and only if $u$ is eventually periodic (as $\tau$ is injective), and Corollary~\ref{cor:effective}.
\end{proof}

\subsection{Factor complexity}

For a sequence $a$ over a finite alphabet, let $p_a(n)$ be the number of distinct words of length $n$ occurring in $a$ (its \emph{factor complexity}). Every $k$-automatic sequence satisfies $p_a(n)=O(n)$ (Cobham~\cite{Cob72}; see~\cite[Thms.~6.3.2 and~10.3.1]{AS03}), and an eventually periodic sequence has bounded complexity.

\begin{proposition}\label{prop:complexity}
Let $r$ be the number of primes $\ell$ for which $u^{[\ell]}$ is not eventually periodic. There is $C>0$ such that the digit sequence $(\tau(u_t))_t$ satisfies $p(n)\le Cn^r$ for all $n\ge1$. In particular $r\le\omega(|G|)$, the number of distinct primes dividing $|G|$.
\end{proposition}

\begin{proof}
By Corollary~\ref{cor:columns}, $\tau(u_t)=\Phi\big((u^{[\ell]}_t)_\ell\big)$ for a fixed map $\Phi$. A factor of length $n$ of $(\tau(u_t))_t$ starting at position $t$ is determined by the factors of length $n$ of the sequences $u^{[\ell]}$ starting at $t$. Hence $p(n)\le\prod_\ell p_{u^{[\ell]}}(n)$, and the bound follows from the linear bound for automatic sequences and the bounded complexity of eventually periodic ones.
\end{proof}

A real number is \emph{normal in base $b$} if every word of length $n$ over $\Sigma_b$ occurs in its expansion with frequency $b^{-n}$; in particular its digit sequence has complexity $b^n$.

\begin{corollary}\label{cor:notnormal}
No number generated by a GCA from a finite configuration is normal in the base in which it is generated. More generally, a real number whose base-$b$ digit sequence has superpolynomial factor complexity, for instance the Champernowne number $C_b=(0.1\,2\,\cdots(b-1)\,10\,11\,12\cdots)_b$, is not generated in base $b$ by any GCA from a finite configuration.
\end{corollary}

\begin{remark}[Classical constants]\label{rem:classical}
It is conjectured that $\pi$, $e$, $\log2$ and every irrational algebraic number~\cite{Bor50} are normal in every base. If this is true, none of these numbers is generated by a GCA from a finite configuration, in any base, and no choice of GCA can prove the transcendence of a classical constant along the lines of Section~\ref{sec:transcendence}. GCA numbers are low-complexity numbers. For irrational algebraic numbers, Adamczewski and Bugeaud~\cite{AB07} proved unconditionally that the factor complexity $p(n)$ of their expansions satisfies $p(n)/n\to\infty$. Hence, if $r\le1$ in Proposition~\ref{prop:complexity}, then $p(n)\le Cn$ and the GCA number is not an irrational algebraic number, i.e.\ it is rational or transcendental; for $r\ge2$ the complexity bound alone does not exclude algebraic numbers, which is why Theorem~\ref{thm:B} needs the stammering argument.
\end{remark}

\section{$\sqrt2$ is generated in real time by a cellular automaton}\label{sec:sqrt2}

\subsection{Statement}

The following theorem is the main result of this section. Its proof needs the preliminary results of Sections~\ref{ssec:online}--\ref{ssec:delivery} and is given at the end of Section~\ref{ssec:delivery}.

\begin{theorem}[Theorem~C]\label{thm:C}
There is a one-dimensional CA of radius $2$, with a quiescent state and a seed state, such that for every $T\ge1$ the state of cell $0$ at time $T$ determines the $T$-th binary digit of $\sqrt2$ after the point. Hence $\sqrt2-1\in\RT_2$.
\end{theorem}

\begin{corollary}
$\RT_2$ contains an irrational algebraic number; hence the CA analogue of Conjecture~\ref{conj:HS} is false. In particular, the binary expansion of $\sqrt2$ is a Fischer produced sequence, which answers the case of $\sqrt2$ of~\cite[Sect.~5, Question~3]{MST18}. If Conjecture~\ref{conj:HS} holds, then $\HS_2\subsetneq\RT_2$. \end{corollary}
Theorem~\ref{thm:algebraic} below extends this Corollary to all real algebraic numbers and all bases.

We work with $\alpha=\sqrt{1/2}=(0.1011010100\cdots)_2$; its $n$-th binary digit $b_n$ is the $(n-1)$-th fractional digit of $\sqrt2$ for $n\ge2$. The CA has three parts:
\begin{enumerate}
\item a \emph{generator} on cells $c\ge0$, computing a signed-digit expansion $\alpha=1+\sum_{i\ge1}s_i2^{-i}$, $s_i\in\{-1,0,1\}$, three digits per time step (Sections~\ref{ssec:online} and~\ref{ssec:generator});
\item a \emph{conversion rule} turning signed digits into binary digits using the sign of the next nonzero signed digit (Section~\ref{ssec:conversion});
\item a \emph{delivery mechanism} on cells $c<0$, bringing each block of signed digits back to cell $0$ exactly when its binary digits are due, after it has seen the next nonzero digit (Section~\ref{ssec:delivery}).
\end{enumerate}

\subsection{The online square-root recurrence}\label{ssec:online}

Let $x=1/2$, $S_0=1$, $W_0=-1/2$ and, for $j\ge1$, $S_j=S_{j-1}+s_j2^{-j}$ and $W_j=2^j(x-S_j^2)$. Then
\[
W_j=2W_{j-1}-2s_jS_{j-1}-s_j^2\,2^{-j}.
\]
The digit $s_j$ is chosen from an estimate $\widehat W$ of $2W_{j-1}$: $s_j=1$ if $\widehat W\ge1/2$, $s_j=-1$ if $\widehat W<-1/2$, and $s_j=0$ otherwise.

\begin{lemma}\label{lem:online}
If $|\widehat W-2W_{j-1}|\le1/4$ at every step, then $e_j=2^j(\alpha-S_j)$ satisfies $|e_j|\le1$ for all $j$. Consequently $|W_j|\le2$, $|\alpha-S_j|\le2^{-j}$ and $\alpha=1+\sum_is_i2^{-i}$.
\end{lemma}

\begin{proof}
We have $e_j=2e_{j-1}-s_j$ and $W_j=e_j(\alpha+S_j)$. Assume $|e_{j-1}|\le1$. Then $\alpha+S_{j-1}\ge2\alpha-1/2>0.9$ (and $\alpha+S_0=\alpha+1$), and $e_{j-1}$ has the sign of $W_{j-1}$. The choice $s_j=1$ needs $2e_{j-1}\in[0,2]$; it is made only if $2W_{j-1}\ge1/4>0$. The choice $s_j=0$ needs $|2e_{j-1}|\le1$; it is made only if $|2W_{j-1}|\le3/4$, and then $|2e_{j-1}|\le(3/4)/0.9<1$. The case $s_j=-1$ is symmetric. Finally $e_0=\alpha-1\in[-1,0]$.
\end{proof}

\subsection{Conversion and lookahead}\label{ssec:conversion}

\begin{lemma}\label{lem:conversion}
Let $\alpha=1+\sum_{i\ge1}s_i2^{-i}$ be irrational, with $s_i\in\{-1,0,1\}$, and let $b_n$ be its $n$-th binary digit. Then, for $n\ge1$,
\[
b_n=\big(|s_n|\bmod 2\big)\oplus\big[\text{the first nonzero }s_i\text{ with }i>n\text{ equals }-1\big].
\]
\end{lemma}

\begin{proof}
Put $T_n=\sum_{i>n}s_i2^{n-i}$. Then $\lfloor2^n\alpha\rfloor=2^nS_n+\lfloor T_n\rfloor$ and $2^nS_n\equiv s_n\pmod2$ for $n\ge1$. Since $\alpha$ is irrational, $T_n\in(-1,1)\setminus\{0\}$ and its sign is the sign of its first nonzero digit; the equality cases would make $\alpha$ dyadic. Hence $\lfloor T_n\rfloor=-1$ exactly when that digit is $-1$, which flips the parity.
\end{proof}

\begin{lemma}\label{lem:lookahead}
If $s_{n+1}=\dots=s_{n+k}=0$, then $k\le n$. Hence the first nonzero digit after position $n$ has index at most $2n+1$.
\end{lemma}

\begin{proof}
The hypothesis gives $|\alpha-p/2^n|\le2^{-n-k}$ for some $p\in\Z$. Since $|2q^2-p^2|\ge1$ for integers $p,q\ge1$, Liouville's argument gives $|\sqrt2-p/q|\ge1/((2\sqrt2+1)q^2)$, hence $|\alpha-p/2^n|\ge2/((2\sqrt2+1)4^n)>2^{-2n-1}$. Therefore $n+k<2n+1$, i.e.\ $k\le n$.
\end{proof}

Producing three signed digits per time step makes digit $2n+1$ available by time about $2n/3$, well before $b_n$ is due at time $n-1$.

\subsection{The generator}\label{ssec:generator}

Fix $\beta=3$ (digits per step), $\gamma=24$ (residual digits per cell), $K=2\beta+10=16$ and $D=4\beta+3=15$. During the step from time $T$ to $T+1$, cell $0$ selects $s_j$ for $j=3T+1,3T+2,3T+3$; at time $T+1$ it holds the \emph{bundle} $B_{T+1}=(s_{3T+1},s_{3T+2},s_{3T+3})$. We write $j=3(T'-1)+r$, $r\in\{1,2,3\}$, for the digits of $B_{T'}$.

\paragraph{Residual} At time $T$ the residual $W_{3T}$ is represented as follows. Cell $0$ holds an integer $E_T$, standing for the part of $W_{3T}$ at relative positions $\le\gamma$ (weight $2^{-i}$ at relative position $i$), scaled by $2^\gamma$. Each cell $c\ge1$ holds digits $w_c[o]\in[-D,D]$, $o=1,\dots,\gamma$, at relative position $\gamma c+o$. Doubling the residual three times per step moves every digit $\beta$ positions towards cell $0$.

\paragraph{Direct and deferred terms} By the recurrence, step $j$ adds to $W_j$ the term $-2s_j$ at relative position $0$, the terms $-s_js_k$ at relative position $k-1$ for $1\le k<j$, and $-s_j^2$ at relative position $j$. Cell $0$ keeps $s_1,\dots,s_K$ and adds directly the terms with $k\le K$ and the squares with $j\le K$. The terms with $K<k<j$ and the squares with $j>K$ are \emph{deferred}.

\paragraph{Storage} For $k>K$ put $q_k=k-1-2\beta$, $c_k=\lfloor q_k/(\gamma+\beta)\rfloor$ and $\sigma_k=q_k\bmod(\gamma+\beta)$. Each cell has $\gamma+\beta$ storage slots; the slots $0,\dots,q_{K+1}-1$ of cell $0$ are pre-filled with dummies. Each bundle moves right one cell per step and, in every cell, deposits its not yet stored digits with index $>K$ into the first free slots. Since digits are produced in order and cells fill in order, $s_k$ is deposited in slot $\sigma_k$ of cell $c_k$, at time $T_k+c_k$, where $T_k=\lceil k/3\rceil$.

\paragraph{Meeting rule} Let $B_{T'}$ be in cell $c$ at time $T$ (so $c=T-T'$), let $s_j$ be its digit in slot $r$, and let $s_k$ ($k<j$) be stored, or being deposited by the same bundle, in slot $\sigma_k$ of cell $c'\in\{c,c-1\}$. If $o=\sigma_k+r+(\gamma+\beta)(c'-c)$ satisfies $1\le o\le\gamma+\beta$, the term $-s_js_k$ is added at relative position $\gamma c+o$ of the residual at time $T+1$. For the square of a digit $s_j$ with $j>K$, the same rule is used with $s_k$ replaced by $s_j$ itself (its own deposit) and $o$ replaced by $o+1$.

\begin{lemma}\label{lem:bookkeeping}
Every deferred term is added exactly once and at the correct place: $-s_js_k$ at relative position $j+k-1-3(T+1)$ and $-s_j^2$ at relative position $2j-3(T+1)$ of $W_{3(T+1)}$.
\end{lemma}

\begin{proof}
The term $-s_js_k$ enters $W_j$ at relative position $k-1$; after the $3(T+1)-j$ further doublings up to $W_{3(T+1)}$ it sits at $j+k-1-3(T+1)$. With $j=3(T'-1)+r$, $c=T-T'$ and $q_k=(\gamma+\beta)c_k+\sigma_k$, this equals $q_k+r-\beta c=\gamma c+\sigma_k+r+(\gamma+\beta)(c_k-c)$, i.e.\ $\gamma c+o$ with $c'=c_k$. Since $\sigma_k+r\in[1,\gamma+2\beta-1]$, exactly one $c\in\{c_k,c_k+1\}$ gives $o\in[1,\gamma+\beta]$. The bundle passes both cells, and $s_k$ has been deposited by then, because $T_k\le T'$. The squares are treated identically, with $2j=j+(j+1)-1$.
\end{proof}

A bundle can disappear once it reaches a cell whose storage is empty, since no stored digit lies further right. All offsets in the meeting rule are local, so every cell computes its terms from cells $c-2,\dots,c+1$.

\paragraph{Update of cells $c\ge1$} The raw digit $x_c[o]$ at offset $o$ is the old digit at relative position $\gamma c+o+\beta$ (in cell $c$ or $c+1$) plus the terms added there. With $t(x)=\lfloor(x+1)/2\rfloor$ and $z(x)=x-2t(x)\in\{-1,0\}$, the new digit is $w_c[o]=z(x_c[o])+t(x_c[o+1])$, where $x_c[\gamma+1]=x_{c+1}[1]$. This is carry-free addition: the transfer $t$ moves one position towards cell $0$.

\paragraph{Update of cell $0$} For $r=1,2,3$ and $j=3T+r$: $E\leftarrow 2E+w_1[r]$ (old digit of cell $1$); $s_j$ is selected from $\widehat W=E\,2^{-\gamma}$; then $E$ is decreased by $s_j\big(2^{\gamma+1}+\sum_{k\le\min(K,j-1)}s_k2^{\gamma+1-k}\big)$ and, if $j\le K$, by $s_j^22^{\gamma-j}$. Finally $E$ receives the deferred terms that land at offsets $o\le\gamma$ of cell $0$, scaled by $2^{\gamma-o}$, and the transfer $t(x_1[1])$ out of cell $1$.

\begin{lemma}\label{lem:bounds}
\begin{enumerate}[label=\textup{(\alph*)}]
\item At most $4\beta$ terms land on a given position at a given step, and all residual digits stay in $[-D,D]$.
\item The estimate used by cell $0$ satisfies $|\widehat W-2W_{j-1}|\le1/10$.
\item $|E_T|<2^{\gamma+2}$.
\end{enumerate}
Hence the generator has finitely many states.
\end{lemma}

\begin{proof}
(a) A position of cell $c$ receives at most $\beta$ terms from the bundle in $c$ with digits stored in $c$, at most $\beta$ with digits stored in $c-1$, at most $\beta$ from the bundle in $c-1$, and at most $\beta$ squares. Then $|x|\le D+4\beta$, $|t(x)|\le(D+4\beta+1)/2$ and $|w|\le1+(D+4\beta+1)/2=D$.
(b) The estimate ignores the digits of cells $c\ge1$, the pending transfer and the deferred terms not yet added. The first two contribute at most $(D+4\beta+1)2^{\beta-\gamma}$ after the $\beta$ doublings within a step. Deferred terms landing in cell $0$ sit at offsets $\ge q_{K+1}+1=K-2\beta+1$ and number at most $4\beta$ per offset, contributing at most $4\beta\,2^\beta\,2^{-(K-2\beta)}<0.095$. Deferred terms for positions $i>\gamma$ number at most $3i/\gamma+4$ per position and contribute $O(2^{\beta-\gamma})$. The total is below $1/10$.
(c) follows from $|W_j|\le2$ (Lemma~\ref{lem:online}) and~(a).
\end{proof}

By Lemmas~\ref{lem:online}, \ref{lem:bookkeeping} and~\ref{lem:bounds}, the digits selected by cell $0$ are those of the recurrence of Section~\ref{ssec:online} with a valid estimate. Hence $\alpha=1+\sum_is_i2^{-i}$, and the bundle $B_T=(s_{3T-2},s_{3T-1},s_{3T})$ is in cell $0$ at time $T$.

\subsection{Delivery by reflection}\label{ssec:delivery}

Fix $W=4$ and $T_{\min}=W+3$. For $T\ge T_{\min}$, cell $0$ also emits a copy $L_T$ of $B_T$, which moves left one cell per step. A \emph{reflector} waits in cell $0$ until time $W$ and then moves left one cell every two steps, so that it is in cell $-\lfloor(t-W)/2\rfloor$ at time $t\ge W$. When $L_T$ meets the reflector it turns into a right-moving copy $R_T$, which moves right one cell per step.

\begin{lemma}\label{lem:reflection}
$R_T$ reaches cell $0$ at time $3T-2W-2$. On its way it crosses exactly the left-moving copies $L_{T'}$ with $T<T'\le3T-2W-2$, in increasing order of $T'$.
\end{lemma}

\begin{proof}
$L_T$ is in cell $-(t-T)$ at time $t$. It meets the reflector when $t-T=\lfloor(t-W)/2\rfloor$; the least solution is $t=2T-W-1$, in cell $-(T-W-1)$. $R_T$ starts one cell to the right at time $t+1$ and needs $T-W-2$ further steps, arriving at time $3T-2W-2$. The copies $L_{T'}$ emitted after $L_T$ and not after that time lie between $R_T$ and cell $0$, ordered by $T'$; crossings are detected locally, because two signals moving in opposite directions are, at the crossing, in the same or in adjacent cells.
\end{proof}

$R_T$ records the sign of the first nonzero digit among the copies it crosses. When it reaches cell $0$, the binary digits $b_{3T-2},b_{3T-1},b_{3T}$ are computed by Lemma~\ref{lem:conversion} and appended to a queue in cell $0$. At time $\tau$, cell $0$ outputs $b_{\tau+1}$, i.e.\ the $\tau$-th fractional digit of $\sqrt2$.

\begin{lemma}\label{lem:queue}
For $T\ge2W+3$, the sign needed for $b_{3T}$ is known when $R_T$ reaches cell $0$, and the three digits are in the queue before they are due. The queue never holds more than $2W+3$ digits.
\end{lemma}

\begin{proof}
By Lemma~\ref{lem:lookahead}, the first nonzero digit after position $3T$ has index at most $6T+1$, so it lies in a bundle $B_{T'}$ with $T'\le2T+1\le3T-2W-2$, which $R_T$ crosses by Lemma~\ref{lem:reflection}. The digits are due at times $3T-3,3T-2,3T-1$ and arrive at time $3T-2W-2\le3T-3$. Arrivals and departures are both periodic, three digits every three steps, and the lead is $2W-1$ steps, which bounds the queue.
\end{proof}

\begin{proof}[Proof of Theorem~\ref{thm:C}]
The digits $b_2,\dots,b_{N_0+1}$ with $N_0=3(2W+3)$ are hard-wired in the local rule, together with a counter up to $N_0$: a component of the state of cell $0$ with values in $\{0,\dots,N_0\}$, which the local rule increases by one at each step until it reaches $N_0$. The local rule does not depend on time; only the state of cell $0$ does. From time $N_0+1$ on, cell $0$ outputs the head of the queue, which is correct by Lemmas~\ref{lem:online}--\ref{lem:queue}. Every component of every state is bounded by Lemmas~\ref{lem:bounds} and~\ref{lem:queue}, and every update reads cells $c-2,\dots,c+2$ only.
\end{proof}

\begin{remark}[Implementation]
We implemented the automaton in Python, with the parameters above, as a single uniform local rule of radius $2$ applied synchronously to all cells; the rule never uses absolute positions. It outputs the first $5000$ binary digits of $\sqrt2$ correctly. In practice a table of $18$ digits suffices, because the lookahead is resolved much earlier than Lemma~\ref{lem:lookahead} guarantees. Over the run, residual digits stay in $[-5,5]$, $|W_j|\le0.913$, and the queue holds at most $9$ digits. The active region at time $T$ is about $[-T/2,T/10]$.
\end{remark}

\begin{remark}
Ridout's theorem (Theorem~\ref{thm:liouville}) bounds the zero runs by $\varepsilon n$ for large $n$, so any rate $\beta>1$ would suffice, but non-effectively. With Liouville's bound the construction is fully explicit.
\end{remark}

\section{Every real algebraic number is generated in real time}\label{sec:algebraic}

The construction of Section~\ref{sec:sqrt2} does not extend directly to degree $d\ge3$: the residual then involves $S_j^2,\dots,S_j^{d-1}$, whose updates contain products of more than two digits, and the meeting rule of Section~\ref{ssec:generator} no longer applies. We proceed differently, in two steps. First, we show that it suffices to emit (signed) digits in order in linear time (Section~\ref{ssec:regularization}); this also proves $\RT_b=\LT_b$. Second, we give a generator for the signed digits of any real algebraic number, based on registers holding all Taylor coefficients of the minimal polynomial at the current approximation (Section~\ref{ssec:taylor}).

Throughout this section, $\Spm=\{-(b-1),\dots,b-1\}$ is the set of \emph{signed base-$b$ digits}.

\subsection{Emitters, speed-up and a delay line}\label{ssec:regularization}

\begin{definition}[Emitters]
Let $\Gamma$ be a finite alphabet and $K\ge1$. An \emph{emitter} is a triple $(F,c,\varepsilon)$, where $F$ is a CA on $A$ with quiescent state $q$, $c\in A^\Z$ is a finite configuration (i.e.\ $c_i=q$ for all but finitely many $i$), and $\varepsilon\colon A\to\Gamma^{\le K}$ maps states to words of length at most $K$. It \emph{emits} $\sigma=\sigma_1\sigma_2\cdots\in\Gamma^\N$ if $\sigma$ is the infinite concatenation $\varepsilon(F^0(c)_0)\,\varepsilon(F^1(c)_0)\,\varepsilon(F^2(c)_0)\cdots$. The \emph{emission time} $p(n)$ is the $t$ such that $\sigma_n$ is a letter of $\varepsilon(F^t(c)_0)$.
\end{definition}

As noted after Definition~\ref{def:RT}, a single seed can first write the finite configuration $c$ and then start the evolution of $F$; this increases every emission time by the same constant. So finite initial configurations may be used freely.

\begin{lemma}[Speed-up]\label{lem:speedup}
If $(F,c,\varepsilon)$ emits $\sigma$ with emission times $p(n)$, then for every integer $k\ge1$ there is an emitter $(F',c',\varepsilon')$, with words of length at most $kK$, that emits $\sigma$ with emission times $p'(n)\le p(n)/k+1$.
\end{lemma}

\begin{proof}
Let $\rho$ be the radius of $F$. Group the cells into blocks $\{kc',\dots,kc'+k-1\}$, $c'\in\Z$. A state of $F'$ at block $c'$ and time $T\ge1$ is the list of the configurations of $F$ on block $c'$ at times $k(T-1)+1,\dots,kT$; at time $0$ it is the configuration of $c$ on block $c'$. These $k$ configurations at block $c'$ are determined by the configuration of $F$ at time $k(T-1)$ (resp.\ $0$) on the blocks $c'-\rho,\dots,c'+\rho$, which is part of the states at time $T-1$. Hence $F'$ is a CA of radius $\rho$ on blocks, and the image $c'$ of $c$ is finite. Let $\varepsilon'$ of a block state be the concatenation of the words $\varepsilon$ of the states of cell $0$ listed in it. Then $\sigma_n$, emitted by $F$ at time $p(n)$, is emitted by $F'$ at time $\lceil p(n)/k\rceil$.
\end{proof}

For $Z\subseteq\Gamma$ and $n\ge1$ let $m_Z(n)=\min\{m>n:\sigma_m\notin Z\}$, assumed to exist for every $n$.

\begin{lemma}[Delay line]\label{lem:delayline}
Let $(F,c,\varepsilon)$ emit $\sigma\in\Gamma^\N$, let $Z\subseteq\Gamma$, and assume there is $C\ge0$ with
\[
p(n)\le n/3+C\quad\text{and}\quad p(m_Z(n))\le n/3+C\qquad\text{for all }n\ge1 .
\]
Then there is a CA $F^*$ with a seed $c^*_s$ and a map $\theta$ such that, for every $n\ge1$, $\theta(F^{*\,n}(c^*_s)_0)=(\sigma_n,\sigma_{m_Z(n)})$.
\end{lemma}

\begin{proof}
Put $R=\lceil(3C+5)/2\rceil$ and $h=R+2$. The automaton $F^*$ has several layers.
\begin{enumerate}[label=(\alph*)]
\item A copy of $(F,c)$, written by the seed (which only shifts all emission times by a constant; we absorb this constant in $C$).
\item At cell $0$, a counter up to $h$, and a table giving $(\sigma_n,\sigma_{m_Z(n)})$ for $n\le h$; for $n\le h$, $\theta$ reads the table.
\item A \emph{delay line} on cells $i\le0$. A \emph{record} is a pair $(\gamma,\nu)$ with $\gamma\in\Gamma$ and $\nu\in(\Gamma\setminus Z)\cup\{?\}$. Each cell $i\le-1$ has three \emph{slots} for records and a flag \emph{open/closed}; each cell has a \emph{left track} holding at most $K$ records, a \emph{right track} holding at most $3$ records, and possibly a \emph{release signal}. Cell $0$ has a queue of at most $6$ records.
\end{enumerate}
\emph{Emission.} At time $t$, cell $0$ writes the letters of $\varepsilon(F^t(c)_0)$ as records with $\nu={?}$ on its left track, except the letters $\sigma_n$ with $n\le h$, which are discarded (cell $0$ counts emitted letters up to $h$). Records on the left track move one cell to the left per step.

\emph{Settling.} When records on the left track are in an open cell with free slots, the first of them, in order, fill the free slots.

\emph{Next symbol.} Whenever a record $\rho_n$ (carrying $\sigma_n$) with $\nu={?}$, settled or on the left track, is in the same cell, at the same time, as settled or left-track records carrying $\sigma_{m}$ with $m>n$ and $\sigma_m\notin Z$, its field $\nu$ is set to $\sigma_{m'}$, where $m'$ is the least such $m$. Indices are not stored: the relative order of records in a cell is determined by the slot order and the order within words, and settled records precede the records on the left track.

\emph{Release.} The release signal leaves cell $0$ at time $R+1$, is in cell $-1$ at time $R+2$ and then moves one cell to the left every two steps, so that it is in cell $-k$ at time $2k+R$. When it is in cell $-k$, the records in the slots of cell $-k$ move to the right track, the cell becomes closed, and closed cells accept no further records. Records on the right track move one cell to the right per step; at cell $0$ they enter the queue.

\emph{Output.} For $n>h$, cell $0$ shows at time $n$ the oldest record of its queue, and removes it.

\emph{Correctness.} For $n>h$ put $k(n)=\lceil(n-h)/3\rceil$. Records travel at the same speed in emission order, so they reach every cell in increasing order of index, with at most $K$ records (one word) per cell on the left track. The release reaches cell $-k$ at time $2k+R$. The record $\rho_n$ reaches cell $-k(n)$ at time $p(n)+k(n)$, and since $n\le3k(n)+h$,
\[
p(n)+k(n)\le k(n)+h/3+C+k(n)=2k(n)+(R+2)/3+C\le 2k(n)+R-1
\]
by the choice of $R$. By induction on $n$, $\rho_n$ settles in cell $-k(n)$: when it passes the cells $-1,\dots,-(k(n)-1)$ they are full or closed, and cell $-k(n)$ is still open and holds exactly the records $\rho_{n'}$ with $k(n')=k(n)$ and $n'<n$. The record carrying $\sigma_{m_Z(n)}$ reaches cell $-k(n)$ (passing through it or settling in it, possibly together with $\rho_n$) at time $p(m_Z(n))+k(n)\le2k(n)+R-1$, by the same computation. All records strictly between $\rho_n$ and it carry symbols of $Z$, so at release $\rho_n$ carries $\nu=\sigma_{m_Z(n)}$.

The records of cell $-k$ reach cell $0$ at time $3k+R$. For $\rho_n$ this is $3k(n)+R\in[n-h+R,n-h+R+2]=[n-2,n]$. Records arrive in increasing order of index, and each $\rho_n$ arrives by time $n$, so the record shown at time $n>h$ is $\rho_n$; the queue never holds more than $6$ records.

\emph{Finiteness.} Each cell holds at most $3$ settled records and at most $K$ records on the left track (words emitted at different times are in different cells). On the right track, the groups released from cells $-k$ and $-(k+1)$ are always $3$ cells apart, so each cell holds at most $3$ records. Hence $F^*$ has finitely many states.
\end{proof}

\begin{lemma}[Conversion]\label{lem:conversionb}
Let $x\in\R\setminus\Q$ with $x=N+\sum_{i\ge1}s_ib^{-i}$, where $N\in\Z$ and $s_i\in\Spm$, and let $d_n$ be the $n$-th base-$b$ digit of $x-\lfloor x\rfloor$. Then the sequence $(s_i)$ is not eventually $0$ and, for every $n\ge1$,
\[
d_n\equiv s_n-\big[\text{the first nonzero } s_i \text{ with } i>n \text{ is negative}\big]\pmod b .
\]
\end{lemma}

\begin{proof}
If $(s_i)$ were eventually $0$, $x$ would be rational. Put $S_n=\sum_{i\le n}s_ib^{-i}$ and $T_n=\sum_{i>n}s_ib^{n-i}$, so that $x=N+S_n+b^{-n}T_n$ and $\lfloor b^nx\rfloor=b^nN+b^nS_n+\lfloor T_n\rfloor$, with $b^nS_n\equiv s_n\pmod b$. Let $m>n$ be the index of the first nonzero $s_i$ with $i>n$. Then $T_n=b^{n-m}\big(s_m+\sum_{i>m}s_ib^{m-i}\big)$ and $\big|\sum_{i>m}s_ib^{m-i}\big|\le\sum_{i>m}(b-1)b^{m-i}=1$, with equality only if $s_i=\pm(b-1)$ for all $i>m$ with a constant sign, which would make $x$ rational. Hence $T_n$ has the sign of $s_m$ and $|T_n|<1$, so $\lfloor T_n\rfloor=-1$ if $s_m<0$ and $\lfloor T_n\rfloor=0$ if $s_m>0$. Finally $d_n\equiv\lfloor b^nx\rfloor\pmod b$.
\end{proof}

For $b=2$ this is Lemma~\ref{lem:conversion}.

\begin{theorem}[Regularization]\label{thm:regularization}
Let $b\ge2$ and $x\in\R$.
\begin{enumerate}[label=\textup{(\alph*)}]
\item If some emitter emits a sequence $(d_n)_{n\ge1}\in\Sigma_b^\N$ with $p(n)\le\lambda n+C$ for constants $\lambda,C$, then $\sum_{n\ge1}d_nb^{-n}\in\RT_b$. In particular $x\in\RT_b$ if the emitted sequence is the base-$b$ expansion of $x-\lfloor x\rfloor$.
\item Let $x\notin\Q$. If some emitter emits $(s_n)_{n\ge1}\in(\Spm)^\N$ with $x=N+\sum_ns_nb^{-n}$ for some $N\in\Z$, with $p(n)\le\lambda n+C$, and if $m(n):=\min\{m>n:s_m\ne0\}$ satisfies $m(n)\le\kappa n+C'$ for constants $\kappa,C'$, then $x\in\RT_b$.
\end{enumerate}
\end{theorem}

\begin{proof}
(b) Choose an integer $k\ge3\lambda(\kappa+1)$ and apply Lemma~\ref{lem:speedup}. The new emission times satisfy $p'(n)\le(\lambda n+C)/k+1\le n/3+C/k+1$ and
\[
p'(m(n))\le\big(\lambda(\kappa n+C')+C\big)/k+1\le n/3+(\lambda C'+C)/k+1 .
\]
Lemma~\ref{lem:delayline} with $Z=\{0\}$ gives a CA whose cell $0$ shows at time $n$ the pair $(s_n,s_{m(n)})$, which determines $d_n$ by Lemma~\ref{lem:conversionb}. Composing $\theta$ with this map gives the output map of Definition~\ref{def:RT}.

(a) Apply Lemma~\ref{lem:speedup} with $k\ge3\lambda$, and Lemma~\ref{lem:delayline} with $Z=\emptyset$ (so that $m_Z(n)=n+1$); cell $0$ shows $d_n$ at time $n$.
\end{proof}

\begin{corollary}\label{cor:RTLT}
$\RT_b=\LT_b$ for every $b\ge2$.
\end{corollary}

\begin{proof}
Let $\xi\in\LT_b$ be generated by a CA $F$, a seed configuration $c_s$, a map $\tau$ and $T(n)=\lambda n$. Then $G=F^\lambda$ is a CA (of radius $\lambda$ times that of $F$), and $\tau(G^n(c_s)_0)=\tau(F^{\lambda n}(c_s)_0)$ for all $n$, so $\xi\in\RT_b$. The inclusion $\RT_b\subseteq\LT_b$ is trivial.
\end{proof}

\begin{remark}
Corollary~\ref{cor:RTLT} is immediate because, in Definition~\ref{def:RT}, the digits are read at the regular times $\lambda n$. (For language recognition by CA, where the input is written in the initial configuration, whether linear time can be reduced to real time is a well-known open problem; see~\cite{Ter12}.) The content of Theorem~\ref{thm:regularization} is different: the emission times may be irregular, with bursts and gaps, as long as the $n$-th digit is emitted within $O(n)$ steps, and in part~(b) the emitted digits are signed and are converted with a lookahead. Grouping cells, which speeds up a computation by any constant factor, is a standard device (it is used, for instance, in~\cite[Sects.~5 and~6]{MT99}); to our knowledge, the delay line, which turns early and irregular emission into output on schedule, and Theorem~\ref{thm:regularization} are new.
\end{remark}

\begin{corollary}[Fischer produced sequences]\label{cor:fischer}
Let $\Gamma$ be a finite alphabet and $\sigma=(\sigma_n)_{n\ge0}\in\Gamma^\N$. The following are equivalent.
\begin{enumerate}[label=\textup{(\roman*)}]
\item $\sigma$ is Fischer produced: there are a CA $F$ on an alphabet $A$, a seed configuration $c_s\in A^\Z$ and a map $\theta\colon A\to\Gamma$ such that $\theta(F^n(c_s)_0)=\sigma_n$ for all $n\ge0$.
\item Some emitter emits $\sigma_1\sigma_2\cdots$ with emission times $p(n)\le\lambda n+C$, for constants $\lambda,C$.
\end{enumerate}
\end{corollary}

\begin{proof}
(i)$\Rightarrow$(ii): let $\varepsilon$ of the state of cell $0$ at time $t\ge1$ be $\theta$ of that state; then $p(n)=n$. (ii)$\Rightarrow$(i): apply Lemma~\ref{lem:speedup} with $k\ge3\lambda$ and Lemma~\ref{lem:delayline} with $Z=\emptyset$, so that $m_Z(n)=n+1$; cell $0$ then shows $\sigma_n$ at every time $n\ge1$, and $\sigma_0$ is put in the seed state.
\end{proof}

By the recoding of~\cite[Prop.~1 and Remark~1]{MST18}, a Fischer produced sequence over $\Gamma$ is also a column of a CA on the alphabet $\Gamma\cup\{0\}$ started from a finite configuration.

\begin{corollary}[Redundant digits]\label{cor:redundant}
Let $x\in\R\setminus\Q$ have finite irrationality exponent: there are $\nu,C_0>0$ with $|x-p/q|\ge C_0q^{-\nu}$ for all $p\in\Z$, $q\ge1$. Let $D'\ge1$, and assume that some emitter emits $(d_n)_{n\ge1}$ with $d_n\in\{-D',\dots,D'\}$, $x=N+\sum_{n\ge1}d_nb^{-n}$ for some $N\in\Z$, and $p(n)\le\lambda n+C$. Then $x\in\RT_b$.
\end{corollary}

\begin{proof}
Choose $g\ge1$ with $B=b^g\ge 2D'/(b-1)+3$. For $k\ge0$ put $V_k=\sum_{i=1}^{g}d_{gk+i}b^{g-i}$, so that $|V_k|\le D'B/(b-1)$ and $x=N+\sum_kV_kB^{-k-1}$. Let $\tau_k=\lfloor V_k/B+1/2\rfloor$ and $E_k=V_k-\tau_kB+\tau_{k+1}$. Then $|E_k|\le B/2+D'/(b-1)+1/2\le B-1$ and, by telescoping, $x=N+\tau_0+\sum_kE_kB^{-k-1}$. Writing $|E_k|$ in base $b$ with $g$ digits and giving every digit the sign of $E_k$ yields a sequence $(s_n)\in(\Spm)^\N$ with $x=N+\tau_0+\sum_ns_nb^{-n}$. A finite memory at cell $0$ (two blocks of $g$ digits) computes it, emitting the digits of block $k$ as soon as block $k+1$ has been emitted; the new emission times are at most $\lambda(n+2g)+C$. If $s_{n+1}=\dots=s_{n+k}=0$, then $|x-p/b^n|\le b^{-n-k}$ for some $p\in\Z$, hence $C_0b^{-\nu n}\le b^{-n-k}$ and $k\le(\nu-1)n+\log_b(1/C_0)$. Theorem~\ref{thm:regularization}(b) applies.
\end{proof}

\subsection{Morphic sequences}\label{ssec:morphic}

A morphism $f\colon A^*\to A^*$ on a finite alphabet $A$ is \emph{prolongable} on $a\in A$ if $f(a)=ax$ with $f^n(x)\ne\varepsilon$ for all $n$; then $f^\omega(a)=\lim_nf^n(a)$ is a fixed point of $f$. A sequence is \emph{morphic} if it equals $h(f^\omega(a))$ for such $f$, $a$ and a coding $h\colon A\to\Gamma$. By~\cite[Thm.~7.5.1]{AS03}, $f$ can be taken non-erasing ($|f(c)|\ge1$ for all $c$). Every $k$-automatic sequence is morphic, for every $k\ge2$ (Cobham; see~\cite[Thm.~6.3.2]{AS03}).

\begin{theorem}\label{thm:morphic}
Every morphic sequence is Fischer produced. In particular, if $u\in\Sigma_b^\N$ is morphic, then $\sum_{n\ge1}u_nb^{-n}\in\RT_b$.
\end{theorem}

\begin{proof}
Let $u=h(w)$ with $w=w_0w_1\cdots=f^\omega(a)$, $f$ non-erasing and prolongable on $a$, and $M=\max_c|f(c)|$. Since $w=f(w)=f(w_0)f(w_1)\cdots$, the following emitter emits $w$ (and hence $h(w)$). Cells $i\ge1$ form a \emph{tape}; cell $i+1$ will hold $w_i$, and initially cell $1$ holds $w_0=a$. A \emph{reader} starts in cell $1$. When it is in cell $i+1$, which holds $w_i$, it spends $|f(w_i)|+2$ steps there: during the first $|f(w_i)|$ steps it launches, one per step, the letters of $f(w_i)$, each as two tokens, a \emph{storage} token moving right and an \emph{emission} token moving left, both at speed $1$ (for $i=0$ the first letter of $f(a)$, which is $w_0$, is skipped). After two more steps it moves to cell $i+2$. A storage token passes over occupied tape cells and settles in the first empty one. An emission token in cell $1$ at time $t$ is emitted by cell $0$ at time $t+1$.

Let $R_i$ be the time at which the reader enters cell $i+1$, so $R_0=0$ and $R_{i+1}=R_i+|f(w_i)|+2\le R_i+M+2$. The tokens launched while the reader holds $w_i$ correspond to the positions $|f(w_0\cdots w_{i-1})|,\dots,|f(w_0\cdots w_i)|-1$ of $w$. Consecutive storage tokens are launched at distinct values of $x-t$, decreasing in launch order, since the reader moves right at speed less than $1$; so they never overlap and they settle in order, $w_n$ in cell $n+1$. Similarly emission tokens are launched at increasing values of $x+t$, so they reach cell $0$ in order, at most one per step. Let $w_n$ be the letter of position $\varphi$ in $f(w_i)$. Since $f$ is non-erasing and $|f(a)|\ge2$, we have $n\ge i+\varphi$ and $n\ge i+1$ for $n\ge1$.

The tape is filled in time: $w_n$ is launched at time $R_i+\varphi+1$ in cell $i+1$ and settles in cell $n+1$ at time at most $R_i+\varphi+1+(n-i)$, while, with $d=n-i\ge1$,
\[
R_n-R_i\ \ge\ (|f(w_i)|+2)+2(d-1)\ \ge\ \varphi+1+2+2(d-1)\ \ge\ \varphi+1+d+1 ,
\]
so $w_n$ is in place before the reader enters cell $n+1$. Finally $w_n$ is emitted at time at most $R_i+\varphi+1+(i+1)+1\le(M+2)i+\varphi+i+3\le(M+3)n+3$. Corollary~\ref{cor:fischer} concludes; the statement on real numbers is the case $\Gamma=\Sigma_b$.
\end{proof}

\begin{remark}
Theorem~\ref{thm:morphic} extends the construction of the Fibonacci word in~\cite{MST18} and, using non-linear CA, that of $q$-automatic sequences for $q$ a prime power in~\cite{RY15}. It answers~\cite[Sect.~5, Question~1]{MST18}, which asks whether every morphic sequence is a column of a CA and whether the CA can be built directly from the morphism, and~\cite[Sect.~2.4, Questions~1 and~2]{Tah20}, on $k$-automatic sequences for $k$ not a prime power (a question already raised in~\cite{RY15}) and on the Tribonacci and $k$-bonacci words. We implemented the emitter together with the speed-up and the delay line: for the Fibonacci, Tribonacci and Thue--Morse words the real-time automaton outputs the first $1500$ letters correctly, and the first $400$ letters for the $6$-automatic sequence of the sums of base-$6$ digits modulo $2$, the Rudin--Shapiro sequence and the characteristic sequence of the squares.
\end{remark}

\subsection{A generator based on Taylor registers}\label{ssec:taylor}

Let $\alpha$ be a real algebraic irrational number of degree $d\ge2$, with minimal polynomial $\mu(X)=\sum_{k=0}^da_kX^k\in\Z[X]$, $a_d\neq0$. For $0\le m\le d$ and $S\in\R$ put
\[
c_m(S)=\sum_{k=m}^d\binom km a_kS^{k-m},
\]
so that $\mu(S+h)=\sum_{m=0}^dc_m(S)h^m$, $c_0=\mu$, $c_1=\mu'$ and $c_d=a_d$. Let $q(X)=\mu(X)/(X-\alpha)\in\R[X]$; since $\alpha$ is a simple root, $q(\alpha)=\mu'(\alpha)\ne0$.

\begin{lemma}[Taylor registers]\label{lem:taylor}
Let $S\in\R$, $s\in\Z$, $j\ge1$ and $S'=S+sb^{-j}$. For $0\le m\le d$ put $D_m=b^{(j-1)(1-m)}c_m(S)$ and $D'_m=b^{j(1-m)}c_m(S')$. Then
\[
D'_m=\sum_{k=m}^d\binom km s^{k-m}\,b^{1-k}\,D_k .
\]
\end{lemma}

\begin{proof}
Since $c_m=\mu^{(m)}/m!$, Taylor's formula gives $c_m(S+h)=\sum_{k=m}^d\binom kmc_k(S)h^{k-m}$. Substituting $h=sb^{-j}$ and $c_k(S)=b^{-(j-1)(1-k)}D_k$, the power of $b$ in front of $D_k$ is $j(1-m)-j(k-m)-(j-1)(1-k)=1-k$.
\end{proof}

The point of Lemma~\ref{lem:taylor} is that the scaled registers $D_m$ are updated by a fixed upper-triangular matrix, depending only on the new digit $s$, with fixed shifts $b^{1-k}$; no shift grows with $j$, and no product of more than one stored digit appears.

\begin{lemma}[Digit selection]\label{lem:selection}
Fix $c^*\in\Q\setminus\{0\}$ and $j_0\ge1$ such that $|q(S)/c^*-1|\le1/(4b)$ whenever $|S-\alpha|\le b^{-j_0}$, and fix $S_{j_0}\in b^{-j_0}\Z$ with $|\alpha-S_{j_0}|\le b^{-j_0}$. For $j>j_0$ let $S_j=S_{j-1}+s_jb^{-j}$, where
\[
s_j=\max\big(-(b-1),\min\big(b-1,\lfloor-\widehat W_j/c^*+1/2\rfloor\big)\big)
\]
and $\widehat W_j$ is any real number with $|\widehat W_j-b^j\mu(S_{j-1})|\le|c^*|/4$. Then $|\alpha-S_j|\le b^{-j}$ for every $j\ge j_0$; hence $\alpha=S_{j_0}+\sum_{j>j_0}s_jb^{-j}$.
\end{lemma}

\begin{proof}
Put $e_j=b^j(\alpha-S_j)$, so that $e_j=be_{j-1}-s_j$, and assume $|e_{j-1}|\le1$. Then $b^j\mu(S_{j-1})=b^j(S_{j-1}-\alpha)q(S_{j-1})=-be_{j-1}q(S_{j-1})$, and with $\hat e=-\widehat W_j/c^*$,
\[
|\hat e-be_{j-1}|\le\frac{|\widehat W_j-b^j\mu(S_{j-1})|}{|c^*|}+b|e_{j-1}|\left|\frac{q(S_{j-1})}{c^*}-1\right|\le\frac14+\frac14=\frac12 .
\]
If no clipping occurs, $|\hat e-s_j|\le1/2$ and $|e_j|=|be_{j-1}-s_j|\le1$. If $s_j=b-1$ because of clipping, then $\hat e\ge b-1/2$, so $b-1\le be_{j-1}\le b$ and $|e_j|\le1$; the case $s_j=-(b-1)$ is symmetric.
\end{proof}

Such $c^*$ and $j_0$ exist: take $c^*\in\Q$ with $|q(\alpha)/c^*-1|\le1/(8b)$ and use the continuity of $q$ at $\alpha$.

\paragraph{Radix-$B$ registers} Fix an integer $g\ge\max(2,d-1)$ and put $B=b^g$. A \emph{register} is a finitely supported family $r=(r_i)_{i\ge0}$ of integers with $|r_i|\le B$ for $i\ge1$; its value is $[\![r]\!]=\sum_{i\ge0}r_iB^{-i}$. So $r_0$ is an integer part, and $r_i$ is the digit at \emph{position} $i\ge1$. We use two operations on finitely supported integer families $x=(x_i)_{i\ge0}$.
\begin{itemize}
\item \emph{Shift.} For $h\in\Z$ write $h=Qg+\varrho$ with $0\le\varrho<g$. For each $i$, write $x_ib^\varrho=uB+v$ with $0\le v<B$; the term $x_iB^{-i}b^h$ equals $vB^{-(i-Q)}+uB^{-(i-Q-1)}$. Collecting these terms, and merging all positions $\le0$ into the integer part, defines a family $\mathrm{sh}_h(x)$ with $[\![\mathrm{sh}_h(x)]\!]=b^h[\![x]\!]$. If $|x_i|\le B$ for $i\ge1$, then $|v|<B$ and $|u|\le b^\varrho+1\le B$, so every position $i\ge1$ of $\mathrm{sh}_h(x)$ receives at most two terms, each bounded by $B$.
\item \emph{Normalization.} If $|x_i|\le\Lambda B$ for $i\ge1$, put $t_i=\lfloor x_i/B+1/2\rfloor$ and define $N(x)_i=x_i-t_iB+t_{i+1}$ for $i\ge1$ and $N(x)_0=x_0+t_1$. Then $[\![N(x)]\!]=[\![x]\!]$ and $|N(x)_i|\le B/2+\Lambda+1/2$, which is at most $B$ if $B\ge2\Lambda+1$.
\end{itemize}
For $1\le k\le d$ and $h=1-k$ we have $Q=0$ if $k\le1$ and $Q=-1$ if $k\ge2$ (as $g\ge d-1$); for $k=0$, $h=1$ and $Q=0$. Hence position $i$ of $\mathrm{sh}_{1-k}(x)$ depends only on positions $i-1$, $i$, $i+1$ of $x$, and position $i\ge1$ of $N(x)$ depends only on positions $i$, $i+1$ of $x$.

Put $\Lambda=2(d+1)(2b)^d$. Given registers $D(j-1)=(D_0(j-1),\dots,D_d(j-1))$ and a digit $s\in\Spm$, define $D(j)$ by
\begin{equation}\label{eq:registerupdate}
D_m(j)=N\Big(\sum_{k=m}^d\binom km s^{k-m}\,\mathrm{sh}_{1-k}\big(D_k(j-1)\big)\Big),\qquad0\le m\le d .
\end{equation}
Each coefficient satisfies $\binom km|s|^{k-m}\le(2b)^d$, and each shifted register contributes at most $2B$ at every position $i\ge1$, so the family inside $N$ is bounded by $\Lambda B$ at positions $i\ge1$. Hence, if $B\ge2\Lambda+1$, $D(j)$ consists of registers, and by Lemma~\ref{lem:taylor} the values $[\![D_m(j)]\!]$ satisfy the recurrence of that lemma.

\begin{proposition}[Generator]\label{prop:generator}
Let $\alpha$, $\mu$ be as above and $b\ge2$. There are $N\in\Z$, $j_0\ge1$ and an emitter emitting a sequence $(s_n)_{n\ge1}\in(\Spm)^\N$ with $\alpha=N+\sum_{n\ge1}s_nb^{-n}$ and emission times $p(n)\le4n$.
\end{proposition}

\begin{proof}
\emph{Constants.} Choose $c^*$, $j_0$, $S_{j_0}$ as in Lemma~\ref{lem:selection}, and put
\[
M=\max\Big(\sup_{|S-\alpha|\le b^{-j_0}}|q(S)|,\ \max_{1\le m\le d}\sup_{|S-\alpha|\le b^{-j_0}}|c_m(S)|\Big).
\]
Choose $g\ge\max(2,d-1)$ with $B=b^g\ge\max(2\Lambda+1,\,8b/|c^*|)$. Let $N=\lfloor S_{j_0}\rfloor$ and let $s_1,\dots,s_{j_0}\in\Sigma_b$ be the base-$b$ digits of $S_{j_0}-N$.

\emph{Registers.} Let $D_m(j_0)$ be the radix-$B$ expansion of the finite $b$-adic number $b^{j_0(1-m)}c_m(S_{j_0})$, with digits in $[0,B)$. For $j>j_0$ let $s_j$ be given by Lemma~\ref{lem:selection} with
\[
\widehat W_j=b\big(D_0(j-1)_0+D_0(j-1)_1B^{-1}\big),
\]
and let $D(j)$ be obtained from $D(j-1)$ and $s_j$ by~\eqref{eq:registerupdate}. By induction on $j$ and Lemma~\ref{lem:taylor}, $[\![D_m(j)]\!]=b^{j(1-m)}c_m(S_j)$; in particular $[\![D_0(j)]\!]=b^j\mu(S_j)$. Moreover $|b^{j+1}\mu(S_j)-\widehat W_{j+1}|=b\,\big|\sum_{i\ge2}D_0(j)_iB^{-i}\big|\le b/(B-1)\le|c^*|/4$, so the hypothesis of Lemma~\ref{lem:selection} holds and $\alpha=S_{j_0}+\sum_{j>j_0}s_jb^{-j}=N+\sum_{n\ge1}s_nb^{-n}$.

\emph{Bounds.} By Lemma~\ref{lem:selection}, $|S_j-\alpha|\le b^{-j_0}$, hence $|[\![D_m(j)]\!]|\le M$ for all $m$ and $j$ (for $m=0$ use $b^j\mu(S_j)=-e_jq(S_j)$ and $|e_j|\le1$; for $m\ge1$ use $b^{j(1-m)}\le1$). As $\big|\sum_{i\ge1}D_m(j)_iB^{-i}\big|\le B/(B-1)\le2$, every integer part satisfies $|D_m(j)_0|\le M+2$. All digits satisfy $|D_m(j)_i|\le B$. The estimate $\widehat W_j$ takes finitely many values, so $s_j$ is a finite function of $(D_0(j-1)_0,D_0(j-1)_1)$.

\emph{The automaton.} Cell $i\ge1$ stores the digits at position $i$ of $D(j)$ and $D(j-1)$ for the current $j$ (the \emph{current} and \emph{previous} vectors), and cell $0$ stores the integer parts in the same way; all components are bounded. Put $t_j=4(j-j_0)$ for $j\ge j_0$. At time $t_j$ ($j>j_0$), cell $0$ creates a signal carrying $s_j$, which moves one cell to the right per step, so that it is in cell $i$ at time $t_j+i$. When the signal arrives, cell $i$ moves its current vector to the previous one and computes the new current vector. The local rule has radius $2$.

We claim that for $j\ge j_0$, $i\ge0$ and $t_j+i\le t<t_{j+1}+i$, cell $i$ holds position $i$ of $D(j)$ as current vector and of $D(j-1)$ as previous vector (for $j>j_0$). The update of cell $i$ at time $t_{j+1}+i$ uses the states at time $t_{j+1}+i-1$. At that time cell $i-1$ (if $i\ge1$) holds the signal $s_{j+1}$ and, as previous vector, position $i-1$ of $D(j)$; for $a\in\{0,1,2\}$, cell $i+a$ holds position $i+a$ of $D(j)$ as current vector, because $t_j+i+a\le t_{j+1}+i-1<t_{j+1}+i+a$ (recall $t_{j+1}-t_j=4$). By the locality of $\mathrm{sh}$ and $N$, position $i$ of $D(j+1)$ is a function of $s_{j+1}$ and of positions $i-1,\dots,i+2$ of $D(j)$, so cell $i$ computes it correctly. Cell $0$ computes $s_{j+1}$ at time $t_{j+1}$ from its integer parts and from position $1$ of $D_0(j)$, held by cell $1$ at time $t_{j+1}-1=t_j+3$, and in the same transition updates its integer parts. This proves the claim by induction.

\emph{Emission.} Let $\varepsilon$ be the word $s_1\cdots s_{j_0}$ at time $0$, the letter $s_j$ when cell $0$ creates the signal $s_j$, and the empty word otherwise. Then $p(n)=0$ for $n\le j_0$ and $p(n)=4(n-j_0)\le4n$ for $n>j_0$.
\end{proof}

\begin{remark}[Implementation]
We implemented the whole construction of this section as explicit uniform local rules: the generator of Proposition~\ref{prop:generator}, started from a single seed (a writer signal lays down the initial registers), the block automaton of Lemma~\ref{lem:speedup}, and the delay line of Lemma~\ref{lem:delayline} with the conversion of Lemma~\ref{lem:conversionb}, with all constants chosen as in the proofs. For $\alpha=\sqrt[3]2$ in base $2$ ($g=11$, $k=48$, $R=6$, $h=8$) the automaton outputs the first $1000$ binary digits correctly; for the real root of $X^4-X-1$ near $1.22$ in base $3$ ($g=10$, $k=60$) it outputs the first $600$ ternary digits correctly. During the runs all digit bounds of Proposition~\ref{prop:generator}, the settling and release conditions of Lemma~\ref{lem:delayline} and the hypotheses on emission times were checked at every step. The block automaton was compared with the direct evolution, configuration by configuration, for $k=48$ and $k=60$.
\end{remark}

\begin{lemma}[Lookahead]\label{lem:lookaheadb}
Let $\alpha=N+\sum_{n\ge1}s_nb^{-n}$ with $s_n\in\Spm$ be algebraic of degree $d\ge2$. There is $C'$ such that, for every $n\ge0$, the first nonzero $s_m$ with $m>n$ has $m\le dn+C'$.
\end{lemma}

\begin{proof}
By Liouville's theorem (Theorem~\ref{thm:liouville}) there is $C_\alpha>0$ with $|\alpha-p/q|\ge C_\alpha q^{-d}$ for all $p\in\Z$, $q\ge1$. If $s_{n+1}=\dots=s_{n+k}=0$, then $p/b^n=N+\sum_{i\le n}s_ib^{-i}$ satisfies $|\alpha-p/b^n|\le\sum_{i>n+k}(b-1)b^{-i}=b^{-n-k}$, hence $C_\alpha b^{-dn}\le b^{-n-k}$ and $k\le(d-1)n+\log_b(1/C_\alpha)$. Take $C'=\log_b(1/C_\alpha)+1$.
\end{proof}

\begin{theorem}\label{thm:algebraic}
Every real algebraic number belongs to $\RT_b$, for every $b\ge2$.
\end{theorem}

\begin{proof}
Rational numbers belong to $\RT_b$ (Proposition~\ref{prop:HSinRT}). If $\alpha$ is irrational of degree $d$, Proposition~\ref{prop:generator} gives an emitter of signed digits with $p(n)\le4n$, and Lemma~\ref{lem:lookaheadb} gives $m(n)\le dn+C'$. Theorem~\ref{thm:regularization}(b) applies.
\end{proof}

\begin{corollary}\label{cor:algLT}
Every real algebraic number belongs to $\LT_b$, for every $b\ge2$.
\end{corollary}

\begin{proof}
$\RT_b\subseteq\LT_b$.
\end{proof}

Corollary~\ref{cor:algLT} also has a direct proof: Newton's iteration with doubling precision, using linear-time multiplication on iterative arrays~\cite{Atr65}, computes $\alpha$ to precision $dn+O(1)$ in $O(n)$ steps, which fixes the first $n$ digits by Liouville's inequality, and Theorem~\ref{thm:regularization}(a) turns this bursty output into a regular one.

\begin{remark}
Theorem~C is the case $\alpha=\sqrt2$ of Theorem~\ref{thm:algebraic}. The automaton of Section~\ref{sec:sqrt2} is much smaller: its generator runs at $3$ digits per step, and the reflection mechanism replaces both the speed-up and the delay line. The automata produced by the proof of Theorem~\ref{thm:algebraic} are explicit but large, because of the radix $B$ and the speed-up factor $k\ge12(d+1)$.
\end{remark}

\section{Which real numbers are generated by cellular automata?}\label{sec:which}

Let $\GCA_b$ be the set of numbers $\xi=\sum_{t\ge0}\tau(u_t)b^{-t-1}$, where $u_t=F^t(c)_{i_0}$ for a GCA $F$ on a finite group, a finite configuration $c$, a cell $i_0\in\Z$ and a map $\tau\colon G\to\Sigma_b$. Let $\mathrm{Alg}$ be the set of real algebraic numbers. We describe what we find about $\GCA_b$ and $\RT_b=\LT_b$.

\begin{proposition}\label{prop:GCAinRT}
\begin{enumerate}[label=\textup{(\arabic*)}]
\item $\GCA_b$ is the set of numbers $\sum_{t\ge0}\varphi\big(a^{(1)}_t,\dots,a^{(r)}_t\big)b^{-t-1}$, where $\ell_1,\dots,\ell_r$ are distinct primes, $a^{(i)}$ is an $\ell_i$-automatic sequence over a finite alphabet $\Delta_i$, and $\varphi\colon\Delta_1\times\dots\times\Delta_r\to\Sigma_b$. In particular $\Q\cap[0,1)\subseteq\GCA_b$, and $\GCA_b$ contains every number whose digit sequence is $k$-automatic with $k$ a prime power.
\item $\GCA_b\subseteq\RT_b$.
\end{enumerate}
\end{proposition}

\begin{proof}
(1) One inclusion is Corollary~\ref{cor:columns}. Conversely, $a^{(i)}$ is a coding of the indicator sequences of its letters, which are $\ell_i$-automatic over $\F_{\ell_i}$, and a direct product of GCAs is a GCA; so it suffices to show that every $\ell$-automatic sequence $v$ over $\F_\ell$ is a coordinate of a column of a linear CA on some $\F_\ell^N$ started from a finite configuration. By Theorem~\ref{thm:RY}, $v$ is a coordinate of $u_t=(F^tc)_0\in\F_\ell^d$, for a linear CA $F$ on $\F_\ell^d$ and a configuration $c$ that is eventually periodic in both directions. The spatially periodic configurations extending the two tails have finite orbits, so there are $a\ge0$ and $P\ge1$ with $F^{a+P}=F^a$ on both; by locality $\delta=F^{a+P}c-F^ac$ has finite support, and by linearity $u_{t+a+P}=u_{t+a}+(F^t\delta)_0$. Let $F'$ act on $\F_\ell^d\times(\F_\ell^d)^{a+P}$: the first component evolves by $F$, and each cell replaces its register $(w_0,\dots,w_{a+P-1})$ by $(w_1,\dots,w_{a+P-1},w_a+z)$, where $z$ is its first component. Starting from $\delta$ and, at cell $0$ only, the register $(u_0,\dots,u_{a+P-1})$, the entry $w_0$ at cell $0$ at time $t$ is $u_t$. The rule of $F'$ is linear and the initial configuration is finite. Eventually periodic sequences are $\ell$-automatic for every $\ell$, which gives $\Q\cap[0,1)\subseteq\GCA_b$; and $k$-automatic sequences, $k=\ell^a$, are $\ell$-automatic.

(2) Translate $c$ so that $i_0=0$; then $(F,c,\tau)$ is an emitter of the digits of $\xi$ with $p(n)=n-1$, and Theorem~\ref{thm:regularization}(a) applies.
\end{proof}

\begin{proposition}\label{prop:upper}
\begin{enumerate}[label=\textup{(\arabic*)}]
\item $\RT_b$ is countable.
\item If $x\in\RT_b$, a Turing machine computes the first $n$ base-$b$ digits of $x-\lfloor x\rfloor$ in $O(n^2)$ steps. In particular every element of $\RT_b$ is computable.
\item There is a computable number $\zeta\in(0,1)$ with $\zeta\notin\RT_b$.
\item If a multitape Turing machine prints the base-$b$ digits of $x-\lfloor x\rfloor$ in order, the $n$-th within $\lambda n+C$ steps, then $x\in\RT_b$.
\end{enumerate}
\end{proposition}

\begin{proof}
(1) There are countably many triples (CA with seed, output map). (2) After $t$ steps the configuration is quiescent outside an interval of length $2\rho t+1$, where $\rho$ is the radius; simulating $n$ steps costs $O(\sum_{t\le n}t)=O(n^2)$. (3) The argument is the diagonal argument of~\cite[Prop.~5]{MST18}, adapted to real numbers. Enumerate effectively all triples $M_1,M_2,\dots$ (alphabet, local rule with quiescent and seed state, output map), and let $d_n(M_k)$ be the $n$-th digit generated by $M_k$. Define $\zeta=\sum_n\zeta_nb^{-n}$ by $\zeta_{3k}=1$ if $d_{3k}(M_k)=0$ and $\zeta_{3k}=0$ otherwise ($k\ge1$), and $\zeta_{3k+1}=0$, $\zeta_{3k+2}=1$ ($k\ge0$). Both digits $0$ and $1$ occur infinitely often, so the expansion of $\zeta$ is neither eventually $0$ nor eventually $b-1$; hence it is the unique base-$b$ expansion of $\zeta$. If $\zeta$ were generated by $M_k$, the generated digit sequence would be this expansion, contradicting $\zeta_{3k}\ne d_{3k}(M_k)$. Computing $\zeta_{3k}$ requires simulating $M_k$ for $3k$ steps, so $\zeta$ is computable. (4) By Cole's theorem~\cite{Col69}, the machine is simulated in real time by an iterative array, which gives an emitter with $p(n)\le\lambda n+C$; apply Theorem~\ref{thm:regularization}(a).
\end{proof}

\begin{proposition}\label{prop:sum}
Let $x,y\in\RT_b$ and assume that $x+y$ is irrational with finite irrationality exponent, i.e.\ there are $\nu,C_0>0$ with $|x+y-p/q|\ge C_0q^{-\nu}$ for all $p\in\Z$, $q\ge1$. Then $x+y\in\RT_b$. In particular $x+r\in\RT_b$ for every $r\in\Q$ if $x\in\RT_b$ is irrational with finite irrationality exponent.
\end{proposition}

\begin{proof}
Let $(x_n)$ and $(y_n)$ be the digits of the fractional parts, emitted in real time by a product of the two automata. Put $s_n=x_n+y_n-(b-1)\in\Spm$; since $\sum_{n\ge1}(b-1)b^{-n}=1$, we have $x+y=N+\sum_ns_nb^{-n}$ for some $N\in\Z$. As in Lemma~\ref{lem:lookaheadb}, a run of $k$ zeros after position $n$ gives $C_0b^{-\nu n}\le b^{-n-k}$, so $m(n)\le\nu n+O(1)$. Theorem~\ref{thm:regularization}(b) applies. For the last statement note that $r\in\RT_b$ by Proposition~\ref{prop:HSinRT} and that $x+r$ has the same irrationality exponent as $x$.
\end{proof}

\begin{proposition}\label{prop:champernowne}
For every $b\ge2$, the Champernowne number $C_b=\sum_{n\ge1}c_nb^{-n}$, whose digit sequence $c_1c_2c_3\cdots$ is the concatenation of the base-$b$ representations of $1,2,3,\dots$, belongs to $\RT_b$.
\end{proposition}

\begin{proof}
By Theorem~\ref{thm:regularization}(a) it suffices to give an emitter of $(c_n)_{n\ge1}$ with $p(n)\le4n$. The counter $k$ is stored in the cells $1,\dots,\ell$, where $\ell=\ell(k)$ is the number of base-$b$ digits of $k$, with the most significant digit in cell $1$; cells $i>\ell$ are blank. Besides its digit $d_i\in\Sigma_b\cup\{\square\}$, a cell $i\ge1$ may carry the following signals: a \emph{trigger} and an \emph{append} signal, moving right, and a \emph{carry}, a \emph{return} signal and a \emph{copy} carrying a digit, moving left, all at speed $1$. The rules are as follows.
\begin{enumerate}[label=(R\arabic*)]
\item The trigger moves right over non-blank cells only. When it enters cell $i$, the cell launches a copy of its current digit $d_i$.
\item Copies move left. When a copy is in cell $1$ at time $t$, cell $0$ emits its digit at time $t+1$.
\item When the trigger enters the last non-blank cell, or a carry enters a cell $i$: if $d_i<b-1$, then $d_i$ is increased by $1$ and a return signal is launched; if $d_i=b-1$ and $i\ge2$, then $d_i:=0$ and the carry moves on to cell $i-1$; if $d_1=b-1$ in cell $1$, then $d_1:=1$ and an append signal is launched.
\item The append signal moves right over non-blank cells; in the first blank cell it writes the digit $0$ and launches a return signal.
\item Return signals move left. When a return signal is in cell $1$ at time $t$, cell $0$ holds the trigger at time $t+1$.
\end{enumerate}
The initial configuration has the trigger in cell $0$ and $d_1=1$.

Let $T_0(k)$ be the time at which cell $0$ holds the trigger while the counter holds $k$; so $T_0(1)=0$. The trigger is in cell $i$ at time $T_0(k)+i$ ($1\le i\le\ell$), and the copy launched there is emitted at time $T_0(k)+2i$; the copies are launched before cell $i$ is modified by the increment (which reaches cell $i<\ell$ at time $T_0(k)+2\ell-i>T_0(k)+i$, and acts on cell $\ell$ in the same transition, after the copy of the old digit is taken). Hence the digits of $k$ are emitted in order, at times $T_0(k)+2,\dots,T_0(k)+2\ell$. If the carry stops in cell $j$, the return signal is launched there at time $T_0(k)+2\ell-j$ and reaches cell $1$ at time $T_0(k)+2\ell-1$, so $T_0(k+1)=T_0(k)+2\ell$. If $k=b^\ell-1$ (overflow), the carry reaches cell $1$ at time $T_0(k)+2\ell-1$, the append signal writes the new digit in cell $\ell+1$ at time $T_0(k)+3\ell$, and $T_0(k+1)=T_0(k)+4\ell$. In both cases the counter then holds the digits of $k+1$, the last copy of $k$ is emitted at time $T_0(k)+2\ell\le T_0(k+1)$, before the first copy of $k+1$, and consecutive copies are two cells apart; so every cell carries a bounded number of signals and the emitter is a CA.

Let $N(k)=\sum_{m\le k}\ell(m)$. Then $T_0(k)\le4N(k-1)$, and the digit $c_n$ with $n=N(k-1)+i$, $1\le i\le\ell(k)$, is emitted at time $T_0(k)+2i\le4n$.
\end{proof}

\begin{remark}
We implemented this emitter together with the speed-up ($k=12$) and the delay line ($R=6$, $h=8$) of Section~\ref{ssec:regularization}; the resulting real-time automaton outputs the first $4000$ digits of $C_b$ correctly for $b=2$ and $b=10$, and the first $2000$ for $b=3$. Proposition~\ref{prop:champernowne} answers~\cite[Sect.~5, Question~2]{MST18} for the Champernowne sequence.
\end{remark}

For $m\ge1$ let $\ell(m)$ be the number of base-$b$ digits of $m$, let $\chi(m)=1$ if $m$ is prime and $\chi(m)=0$ otherwise, and let $S(m)=\sum_{q<m,\ q\text{ prime}}\ell(q)$.

\begin{proposition}\label{prop:copeland}
For every $b\ge2$, the Copeland--Erd\H{o}s number $E_b=\sum_{n\ge1}\kappa_nb^{-n}$, whose digit sequence $\kappa_1\kappa_2\kappa_3\cdots$ is the concatenation of the base-$b$ representations of the primes $2,3,5,7,11,\dots$, belongs to $\RT_b$.
\end{proposition}

\begin{proof}
By Theorem~\ref{thm:regularization}(a) it suffices to give an emitter of $(\kappa_n)_{n\ge1}$ with $p(n)\le\lambda n+C$. It is the product of the CA of Theorem~\ref{thm:fischer}, whose cell $0$ knows $\chi(t)$ at time $t$, and of the following layers on the cells $i\ge1$; all signals and tokens move at speed $1$.
\begin{enumerate}[label=(P\arabic*)]
\item \emph{Tape.} Each cell has a slot, empty or holding a bit. At every time $t\ge1$, cell $0$ launches a \emph{storage token} carrying $\chi(t)$; storage tokens move right over cells with a filled slot and settle in the first cell with an empty slot.
\item \emph{Walker and counter.} A \emph{walker} sits in some cell $m$; the cells $m-\ell(m)+1,\dots,m$ hold the base-$b$ digits of $m$, the most significant one leftmost, and all other cells hold no digit.
\item \emph{Shift wave.} When the walker moves from cell $m$ to cell $m+1$, it launches in cell $m+1$ a \emph{shift wave} with carry $1$, which moves left. If the wave, with carry $c$, is in cell $y$ and cell $y-1$ holds the digit $d$, then at the next step cell $y$ holds $(d+c)\bmod b$ and the wave is in cell $y-1$ with carry $\lfloor(d+c)/b\rfloor$; if cell $y-1$ holds no digit, then cell $y$ holds $1$ if $c=1$ and no digit if $c=0$, and the wave disappears.
\item \emph{Walker moves.} Two steps after arriving in cell $m$, and as soon as the slot of cell $m$ is filled, the walker reads it. If it holds $0$, the walker is in cell $m+1$ at the next step. If it holds $1$, the walker starts a \emph{readout}: a signal $G$ moves left to the leftmost digit of the block and turns there into a signal $R$, which moves right back to the walker (if $\ell(m)=1$, then $R$ starts in cell $m$). When $R$ is in a cell $y$ at time $t$, an \emph{emission token} carrying the digit of cell $y$ is in cell $y$ at time $t+1$; emission tokens move left, and when a token is in cell $1$ at time $t$, cell $0$ emits its digit at time $t+1$. If $R$ is in the cell of the walker at time $t$, the walker is in cell $m+1$ at time $t+2$.
\end{enumerate}
Initially the walker is in cell $1$, which holds the digit $1$.

The storage token of $\chi(t)$ is in cell $i$ at time $t+i$ and settles in cell $t$ at time $2t$; distinct tokens have distinct values of $x-t$, so they never meet. Let $A(m)$ be the time at which the walker arrives in cell $m$, so $A(1)=0$. We claim that $A(m)=3m-2+2S(m)$ for $m\ge2$ and that, for every cell $y$, from time $A(m)+m+1-y$ until the walker leaves cell $m$, cell $y$ holds the digit it has in the block of $m$ (no digit if $y\le m-\ell(m)$). The shift wave launched at time $A(m+1)$ is in cell $y$ at time $A(m+1)+(m+1-y)$ and has rewritten cell $y$ at time $A(m+1)+m+2-y$. It reads cell $y-1$ at time $A(m+1)+m+1-y$, after the previous wave has rewritten it (at time $A(m)+m+2-y$), because $A(m+1)\ge A(m)+3$; the two waves move at the same speed, so they never meet, and the new one stops at the old leftmost digit. Hence the block of $m$ is replaced by the block of $m+1$, shifted one cell to the right, cell by cell: cell $y$ holds its new digit (or no digit, to the left of the new block) from time $A(m+1)+m+2-y$ on. Note that the whole block is in place only after about $\ell(m+1)$ steps; what is used below is that each digit is in place when the readout reaches it. The slot of cell $m$ is filled at time $2m+1\le A(m)+2$ for $m\ge2$, so the walker reads it at time $D(m)=A(m)+2$ (and $D(1)=3$). If $\chi(m)=0$, then $A(m+1)=D(m)+1$. If $m=p$ is prime, $G$ is in cell $y$ at time $D(p)+1+(p-y)=A(p)+p+3-y$; by then cells $y$ and $y-1$ hold their final values, which are in place from times $A(p)+p+1-y$ and $A(p)+p+2-y$, so $G$ stops at the correct leftmost cell, and $R$, which enters each cell later still, reads the correct digits; $R$ starts in the leftmost cell $y_0=p-\ell(p)+1$ at time $D(p)+\ell(p)$ and is in cell $y_0+i-1$ at time $D(p)+\ell(p)+i-1$; the token launched there is emitted at time $D(p)+p+2i$, for $1\le i\le\ell(p)$; and $A(p+1)=D(p)+2\ell(p)+1$. By induction $A(m)=3m-2+2S(m)$.

Hence the $i$-th digit of $p$, which is $\kappa_n$ with $n=S(p)+i$, is emitted at time
\[
p(n)=D(p)+p+2i=4p+2n .
\]
The emission times are distinct, so at most one emission token is in a cell at a time, and every cell carries a bounded amount of information. Finally, by Chebyshev's estimate there is $c_0>0$ with $\theta(x)=\sum_{q\le x,\ q\text{ prime}}\ln q\ge c_0x$ for $x\ge2$~\cite[Thm.~414]{HW08}. For $p\ge3$, since $\ell(q)\ge\ln q/\ln b$,
\[
n>S(p)\ge\frac{\theta(p-1)}{\ln b}\ge\frac{c_0(p-1)}{\ln b},
\]
so $p\le1+n\ln b/c_0$ and $p(n)\le(2+4\ln b/c_0)\,n+4$.
\end{proof}

\begin{remark}
Proposition~\ref{prop:copeland} answers~\cite[Sect.~5, Question~2]{MST18} for the Copeland--Erd\H{o}s sequence. Every word $w$ over $\Sigma_b$ occurs in $(\kappa_n)$: if $u$ is the integer with base-$b$ representation $1w$, then by the prime number theorem the interval $[u\,b^k,(u+1)\,b^k)$ contains a prime for $k$ large, and the representation of this prime begins with $1w$. So $(\kappa_n)$ has factor complexity $b^n$ and $E_b\notin\GCA_b$ by Corollary~\ref{cor:notnormal}. Moreover $E_{10}$ is normal in base $10$~\cite{CE46}. We implemented the layers (P1)--(P4) as local rules, with the bits $\chi(t)$ given to cell $0$ by a table instead of Fischer's array, together with the speed-up and the delay line. For $b=10$, $2$ and $3$ the emitter outputs the first $5410$ digits of $E_b$ exactly at the times $p(n)=4p+2n$ computed above, and the real-time automaton outputs the first $150$ digits of $E_b$ correctly.
\end{remark}

\begin{theorem}\label{thm:e}
$e\in\RT_b$ for every $b\ge2$.
\end{theorem}
\proof
The proof is an infinite, pipelined version of the classical spigot algorithm for $e$~\cite{Sal68}, based on the factorial number system. Write
\[
e-2=\sum_{k\ge2}\frac{a_k(0)}{k!},\qquad a_k(0)=1 .
\]
A step multiplies the value by $b$ and removes an integer digit. The point is that in the factorial number system the carry leaving position $k+1$ is a bounded integer entering at the units of position $k$, while $a_k$ is of size $k$; so position $k$ can choose its own quotient from its leading digits, ignoring the incoming carry, and the carry is absorbed later at its lowest digit.

\paragraph{Constants} Let $C=\lfloor0.6b+0.6\rfloor$, $D=\lceil(b/2+C+1/2)\,b/(b-1)\rceil$, let $t\ge2$ be minimal with $\eta:=b^{2-t}\big(D/(b-1)+0.6\big)/(1-b^{1-t})\le1/20$, and put $k_0=\max(20C,2b)+1$, $W=8$ and $\lambda=W(t+2)+2$.

\paragraph{The arithmetic} Step $j\ge1$ transforms $(a_k(j-1))_{k\ge2}$ into $(a_k(j))_{k\ge2}$ and produces a digit $d_j$:
\begin{itemize}
\item for $k\ge k_0$: $a_k(j)=b\,a_k(j-1)-q_k(j)\,k+q_{k+1}(j)$, where $q_k(j)=\lfloor b\hat a/\hat k+1/2\rfloor$ is computed from the leading digits $\hat a$ of $a_k(j-1)$ and $\hat k$ of $k$ (see below);
\item for $2\le k<k_0$, downwards from $k=k_0-1$: $x=b\,a_k(j-1)+q_{k+1}(j)$, $q_k(j)=\lfloor x/k\rfloor$, $a_k(j)=x-q_k(j)k\in[0,k)$;
\item $d_j=q_2(j)$.
\end{itemize}
Let $V(j)=\sum_{k\ge2}a_k(j)/k!$. If the $a_k$ satisfy $|a_k|\le k$ and the $q_k$ are bounded, the series converge absolutely and
\[
V(j)=bV(j-1)+\sum_{k\ge2}\frac{q_{k+1}(j)}{k!}-\sum_{k\ge2}\frac{q_k(j)}{(k-1)!}=bV(j-1)-d_j ,
\]
so that $e-2=\sum_{j\le J}d_jb^{-j}+b^{-J}V(J)$ for every $J$, and $e-2=\sum_{j\ge1}d_jb^{-j}$ since $V(J)$ is bounded.

\paragraph{Representation} For $k\ge k_0$ let $\ell=\ell(k)$ be the number of base-$b$ digits of $k$ and $L=\ell+1$. Position $k$ is a \emph{block} of $L$ consecutive cells, with offsets $0,\dots,L-1$: offset $p\ge1$ holds the $p$-th digit $\kappa_p$ of $k$ (so $\kappa_0=0$ and $\kappa_1\ge1$) and a digit $r_p$ of $a_k$ with $|r_p|\le D$, and offset $0$ (the \emph{top}) holds an integer $r_0$, so that $a_k=\sum_{p=0}^{L-1}r_pb^{L-1-p}$. Let $m=\min(t,L-1)$, $\hat a=\sum_{p\le m}r_pb^{m-p}$ and $\hat k=\sum_{1\le p\le m}\kappa_pb^{m-p}$. We claim, by induction on $j$, that $|a_k(j)|\le0.6k$, $|q_k(j)|\le C$, $|r_p|\le D$ for $p\ge1$, and hence $|r_0|\le0.6b+D/(b-1)$ since $k<b^{L}$. Indeed, if $L-1>t$, then with $u=b^{L-1-t}\le b^{1-t}k$ the neglected digits contribute at most $Du/(b-1)$ to $a_k$ and less than $u$ to $k$, which gives $|b\hat a/\hat k-ba_k/k|\le\eta$ (and the estimate is exact if $L-1\le t$). Hence $|ba_k-q_kk|\le(1/2+\eta)k$, and $|a_k(j)|\le0.55k+C\le0.6k$ since $k\ge20C$; also $|q_k|\le|b\hat a/\hat k|+1/2\le0.6b+0.5+\eta$, so $|q_k|\le C$. The update of the digits is carry-free: the raw digit at offset $p\ge1$ is $r_{p+1}-q_k\kappa_p$ (plus $q_{k+1}$ at offset $L-1$), of absolute value at most $D+Cb$; with $\rho(y)=\lfloor y/b+1/2\rfloor$ the new digit is $y_p-b\rho(y_p)+\rho(y_{p+1})$, of absolute value at most $b/2+(D+Cb)/b+1/2\le D$, and the top receives $br_0+r_1+\rho(y_1)$. The value identity of the step holds exactly. For $k<k_0$ the carries are bounded by $b+C$, so $|d_j|\le b+C$.

\paragraph{The automaton} Cell $0$ (the \emph{head}) holds $a_2,\dots,a_{k_0-1}$; the blocks of $k=k_0,k_0+1,\dots$ follow, block $k_0$ starting at cell $1$; let $P(k)$ be the first cell of block $k$.
\begin{itemize}
\item \emph{Waves.} At time $\lambda j$ the head performs step $j$ for $k<k_0$, using the value $q_{k_0}(j)$ stored at the top of block $k_0$, emits $d_j$, and launches the wave of step $j$, which moves right one cell every $W$ steps and is in cell $x$ at time $\lambda j+Wx$. When it enters the top of block $k$ it takes the stored value $q_k(j)$ and carries it through the block; every cell updates its digit when the wave enters it, using only the step-$(j-1)$ digits of the two cells to its right and, at the two lowest offsets, the value $q_{k+1}(j)$ stored at the top of block $k+1$.
\item \emph{Decisions.} $Wt+1$ steps after the wave of step $j$ has left the top of block $k$, the top reads the offsets $1,\dots,m$, which by then hold step-$j$ digits, and stores $q_k(j+1)$. This happens at time $\lambda j+W(P(k)+t)+1$, before the cells $P(k)-2$, $P(k)-1$ of block $k-1$ need it at time $\lambda(j+1)+W(P(k)-2)$, because $\lambda\ge W(t+2)+2$. For $j=0$ the stored value is $q_k(1)=0$, since $a_k(0)=1$ and $k\ge2b+1$.
\item \emph{Builder.} A counter of $k$, as in the proof of Proposition~\ref{prop:champernowne} but with the trigger moving one cell every two steps, launches for each $k\ge k_0$ a train of tokens (a start token, the digits of $k$, an end token) moving right at speed $1$; tokens pass over built cells, and the start and digit tokens settle in the first free cell, the start token creating a top; the end token does not settle: in the first free cell it marks the cell to its left as the lowest offset of the block, sets $a_k=1$ there, and disappears. So block $k$ occupies exactly $\ell(k)+1$ cells. A counter cycle lasts at most $5\ell(k)$ steps, so block $k$ is complete at time at most $6P(k)+2\ell(k)+2$, before the first wave reaches it at time $\lambda+WP(k)$.
\end{itemize}
Each cell carries a bounded amount of information, so this is an emitter of $(d_j)$ with $p(j)=\lambda j$.

\paragraph{Conclusion} The partial quotients of the continued fraction $e=[2;1,2,1,1,4,1,1,6,\dots]$ (Euler) satisfy $a_{n+1}\le n+2$, while the denominators of the convergents grow exponentially; hence $|e-p/q|\ge1/((a_{n+1}+2)q^2)\ge q^{-3}$ for $q$ large, and $e$ has finite irrationality exponent. Corollary~\ref{cor:redundant} gives $e\in\RT_b$.\qed

\begin{remark}
We implemented this automaton (head, blocks, waves, decisions and builder, as uniform local rules). In base $10$ ($t=4$, $k_0=121$, $\lambda=50$) it emits the first $400$ redundant digits of $e$, in base $3$ the first $400$ and in base $2$ the first $600$, with all the bounds above checked at every step. Composed with the conversion of Corollary~\ref{cor:redundant}, the speed-up and the delay line, the resulting real-time automaton outputs correctly the first $80$ decimal digits and the first $40$ ternary digits of $e$.
\end{remark}

\paragraph{Summary} The known inclusions and separations are
\[
\Q\cap[0,1)\ \subsetneq\ \GCA_b\ \subsetneq\ \RT_b=\LT_b\ \subsetneq\ \{\text{computable reals}\},\qquad \mathrm{Alg}\subseteq\RT_b .
\]
\begin{itemize}
\item $\Q\subsetneq\GCA_b$: the GCA $c'_i=c_{i-1}+c_i+c_{i+1}$ over $\Z/2\Z$, started from a single $1$ at cell $-1$ and read at cell $0$, gives the digits $v_2(t+1)\bmod 2$ (Step~1 of the proof of Theorem~\ref{thm:trinomial}), which are not eventually periodic. The resulting number is $2$-automatic, hence transcendental.
\item $\GCA_b\subsetneq\RT_b$: the Champernowne number $C_b$ belongs to $\RT_b$ (Proposition~\ref{prop:champernowne}). Its digit sequence contains every word over $\Sigma_b$, so $C_b\notin\GCA_b$ by Corollary~\ref{cor:notnormal}. For $b=10$, $C_{10}$ is normal~\cite{Cha33} and transcendental~\cite{Mah37}. Likewise $E_b\in\RT_b\setminus\GCA_b$ for the Copeland--Erd\H{o}s number (Proposition~\ref{prop:copeland} and the remark after it), and $E_{10}$ is normal~\cite{CE46}.
\item $\RT_b\subsetneq\{\text{computable reals}\}$: Proposition~\ref{prop:upper}(3).
\item Algebraic numbers: $\mathrm{Alg}\subseteq\RT_b$ (Theorem~\ref{thm:algebraic}), whereas $\mathrm{Alg}\cap\GCA_b=\Q\cap[0,1)$ is Conjecture~\ref{conj:GCA}, proved for the subclasses covered by Theorems~\ref{thm:separable} and~\ref{thm:B}.
\item Classical constants: $e\in\RT_b$ (Theorem~\ref{thm:e}), whereas $e$, $\pi$ and $\log2$ are conjecturally not in $\GCA_b$, being conjecturally normal (Remark~\ref{rem:classical}). Whether $\pi\in\RT_b$ is open (Problem~\ref{prob:pi}).
\item Morphic digit sequences: every real number whose base-$b$ digits form a morphic sequence, in particular every automatic number in any base, belongs to $\RT_b$ (Theorem~\ref{thm:morphic}).
\item With arbitrary infinite initial configurations, a single GCA generates every real number in $[0,1]$ (Remark~\ref{rem:infinite}).
\end{itemize}

\section{Conjectures and open problems}\label{sec:open}

\subsection{Real-time CA reals}

\begin{problem}\label{prob:pi}
Does $\pi$ belong to $\RT_b$? Since $\pi$ has finite irrationality exponent, by Corollary~\ref{cor:redundant} it is equivalent to ask whether a CA can emit a bounded-digit base-$b$ expansion of $\pi$ in linear time.
\end{problem}

The method of Theorem~\ref{thm:e} does not apply directly. The spigot of Rabinowitz and Wagon writes $\pi=2+\frac13\big(2+\frac25\big(2+\frac37(2+\cdots)\big)\big)$, a mixed radix with ratios $k/(2k+1)$; the carry leaving position $k$ is $q_k\cdot k$, of the same size as the digits of position $k-1$, so it cannot be ignored when position $k-1$ chooses its quotient. Grouping $G$ consecutive positions makes the carry relatively small, of order $2^{-G}$, and the arithmetic then works with decisions that ignore incoming carries (we checked this numerically). But the carry $q\cdot\prod_{k\in\text{group}}k$ affects the leading digits of the previous group, whose block has length of order $\log g$ for the $g$-th group; in a one-dimensional CA this information reaches the leading digits only after a number of steps that grows with $g$, and each step multiplies the pending carry by $b$. In dimension two the blocks could be laid out so that this obstruction disappears.

\begin{problem}
Is $\RT_b$ closed under addition and multiplication? Is it closed under translation by rational numbers? Does $\RT_b$ depend on $b$?
\end{problem}

By Proposition~\ref{prop:sum}, the only obstruction to closure under addition comes from sums with infinite irrationality exponent (Liouville-type numbers), where the carry lookahead can grow superlinearly. The same lookahead problem arises for multiplication and for changes of base.

\begin{problem}
Find a number in $\RT_b\setminus\HS_b$ and prove that it does not belong to $\HS_b$ without assuming any conjecture.
\end{problem}

By Theorem~\ref{thm:algebraic} this would follow from the Hartmanis--Stearns conjecture, but an unconditional separation requires lower bounds for multitape Turing machines.

\begin{problem}
Is the prime constant $\sum_{p\text{ prime}}2^{-p}$, which lies in $\RT_2$ by Theorem~\ref{thm:fischer}, transcendental? More generally, are numbers generated by CAs whose space-time diagrams consist of finitely many signals of rational slope always rational or transcendental?
\end{problem}

\begin{problem}
Find small explicit real-time automata for algebraic numbers of degree $d\ge3$, in the spirit of Section~\ref{sec:sqrt2}, and determine the minimal number of states needed to generate a given algebraic number.
\end{problem}

\subsection{Transcendence for GCA reals}

\begin{conjecture}\label{conj:GCA}
For every finite group $G$, every GCA $F$ on $G$, every finite configuration $c$, every column and every output map $\tau$, the number $\xi$ of Section~\ref{sec:transcendence} is rational or transcendental.
\end{conjecture}

By Theorems~\ref{thm:separable} and~\ref{thm:B} the conjecture holds for separable $\tau$, and for arbitrary $\tau$ under the vanishing-window hypothesis with at most three relevant primes. The smallest open instances are the four exceptional radius-$1$ rules over $\Z/6\Z$ of Corollary~\ref{cor:Z6}, for example $(\lambda_{-1},\lambda_0,\lambda_1)=(1,1,5)$ with the natural encoding $\tau(g)=g$.

\begin{problem}[Hadamard products]\label{prob:hadamard}
Let $a$ be $p$-automatic and $a'$ be $q$-automatic, with $p\ne q$ primes, and let $\varphi$ take values in $\Sigma_b$. Is $\sum_n\varphi(a_n,a'_n)b^{-n}$ always rational or transcendental?
\end{problem}

By Theorem~A, Conjecture~\ref{conj:GCA} reduces to this question for columns with at most two components $u^{[\ell]}$ that are not eventually periodic, since eventually periodic components can be absorbed into either of the other two. With three or more such components it does not: for instance, two aperiodic components that are automatic in distinct prime bases cannot be merged into a single automatic sequence, by Cobham's theorem applied to the two projections. The general case requires the analogous question for $r$ sequences automatic in pairwise distinct prime bases. Remark~\ref{rem:numerics} suggests that Condition $(\ast)_\omega$ fails in general, and Theorem~\ref{thm:AF} does not apply, since the generating series is a Hadamard product of Mahler functions for multiplicatively independent transformations.

\begin{problem}
Remove the bound $|\cP'|\le3$ in Theorem~\ref{thm:B}.
\end{problem}

For four or more primes the argument needs three vanishing windows to overlap. This amounts to the orbit of a diagonal flow on the torus $\R^r/\bigoplus_i(\log p_i)\Z$ meeting a given box, which would follow from the $\Q$-linear independence of the numbers $1/\log p_i$; that independence is not known (compare the footnote on this point in~\cite{AF26}).

\begin{problem}
Determine which GCA reals are algebraically independent, for instance numbers generated by different columns, initial configurations or output maps of the same GCA.
\end{problem}

\subsection{Structure of GCA diagrams}

\begin{problem}[Higher dimensions]
Does Theorem~A hold for $d$-dimensional GCAs, with $(d+1)$-dimensional automatic arrays?
\end{problem}

Lemmas~\ref{lem:eventualimage}--\ref{lem:twist}, \ref{lem:directproduct} and~\ref{lem:particles} do not use the dimension, and Theorem~\ref{thm:salon} holds in any number of variables; the points to check are the shear convention and the Presburger description of Proposition~\ref{prop:centerless}.

\begin{problem}
Extend Theorem~A to GCAs on group subshifts.
\end{problem}

\begin{problem}
Does $\GCA_b$ contain every automatic number? By Proposition~\ref{prop:GCAinRT}(1) it contains the $k$-automatic ones for $k$ a prime power; the question is which $k$-automatic sequences with $k$ not a prime power, e.g.\ $k=6$, are codings of tuples of $\ell$-automatic sequences, $\ell$ prime.
\end{problem}

\begin{problem}
Bound the size of the automata of Corollary~\ref{cor:effective} in terms of $|G|$, the radius and the length of $c$, and determine the complexity of deciding eventual periodicity of a column.
\end{problem}

\section*{Declarations}
We used Claude (Anthropic) to assist with some aspects
of preparing this manuscript (editing, reformulating propositions, and checking proofs). The authors assume responsibility for all content.

\bibliographystyle{amsplain}
\bibliography{refs}

\end{document}